\documentclass[letterpaper, 11pt]{article}

\usepackage{amsmath, amssymb, amsfonts, amsthm}
\usepackage{bm}
\usepackage{mathtools}
\usepackage{mathrsfs}
\usepackage{geometry}
\usepackage{setspace}
\usepackage[utf8x]{inputenc}
\usepackage{algpseudocode,algorithmicx,algorithm}
\usepackage[T1]{fontenc}
\usepackage{lmodern}
\usepackage{graphicx}
\usepackage{enumerate}
\usepackage[natural, dvipsnames]{xcolor}
\usepackage{tikz}
\usepackage{verbatim}
\usepackage{hyperref}
\usepackage{cancel}
\usepackage[all]{xy}
\usepackage{mdframed}
\usepackage[capitalize]{cleveref}
\usepackage{todonotes}
\usepackage{algpseudocode}
\usepackage{comment}
\usepackage{booktabs}
\usepackage{tabularx}
\usepackage{array}
\usepackage{float}

\usepackage{float}
\usepackage{xcolor}
\usepackage{colortbl}

\definecolor{pqhead}{RGB}{232,239,246}
\definecolor{pqrule}{RGB}{157,174,190}

\usepackage[numbers]{natbib}

\usepackage{enumitem}

\usepackage{indentfirst}
\theoremstyle{plain}
\newtheorem{thm}{Theorem}[section]
\newtheorem{lemma}[thm]{Lemma}
\newtheorem{prop}[thm]{Proposition}

\theoremstyle{definition}

\theoremstyle{remark}

\newcommand{\Z}{\mathbb{Z}}

\newcommand{\F}{\mathbb{F}}

\newcommand{\cC}{\mathcal{C}}

\newcommand{\cL}{\mathcal{L}}

\newcommand{\spa}{\mathrm{span}}
\newcommand{\ord}{\mathrm{ord}}

\newcommand{\Gal}{\mathrm{Gal}}

\newcommand{\floor}[1]{\left\lfloor #1 \right\rfloor}
\newcommand{\ceil}[1]{\left\lceil #1 \right\rceil}

\newcommand{\rank}{\mathrm{rank}}

\def\g{{\mathfrak{g}}}

\begin{document}

\title{Explicit One-Point Algebraic Geometry Codes Achieving List Decoding Capacity}

\author{
Chaoping Xing \qquad Chen Yuan \qquad Ruiqi Zhu\\[0.8em]
\normalsize School of Computer Science, Shanghai Jiao Tong University\\[0.3em]
\normalsize \texttt{\{xingcp,chen\_yuan,sjtuzrq7777\}@sjtu.edu.cn}
}
\date{}
\maketitle

\begin{abstract}
Alrabiah, Goyal, and Guruswami (2026) recently constructed explicit Reed-Solomon codes achieving list decoding capacity over alphabets of size polynomial in the code length. In this paper, we explicitly construct one-point algebraic geometry codes achieving list decoding capacity over alphabets of constant size. For every prime $p$ and every $0<\varepsilon<1$, we choose a finite field of size $p^{O_\varepsilon(1)}$ independently of the code length. Over this field, for every sufficiently large integer $n$ and every integer $1\leq k<(1-\varepsilon)n$, we construct an AG code of length $n$ and dimension $k$ that can be list decoded from a fraction $1-k/n-\varepsilon$ of errors with list size at most $\floor{2(1-k/n)/\varepsilon}$. For fixed $p$ and $\varepsilon$, both construction and list decoding take deterministic time polynomial in $n$.
\end{abstract}

\section{Introduction}\label{sec:introduction}
Reed-Solomon (RS) codes and algebraic geometry (AG) codes are two fundamental families of algebraic codes. An RS code of length $n$ and dimension $k$ over a finite field $\F_q$ is obtained by evaluating polynomials of degree less than $k$ at $n$ distinct elements of $\F_q$~\cite{RS60}. It has rate $R=k/n$ and minimum distance $n-k+1$, attaining the Singleton bound. However, the requirement $n\leq q$ means that the field size must grow with the code length.

AG codes, introduced by Goppa~\cite{Goppa81}, extend this construction to functions on algebraic curves. A one-point AG code uses the entire Riemann-Roch space of functions with no poles outside a fixed rational point and pole order at most a prescribed integer $s$ at that point. Each codeword symbol is a single evaluation of the message function. For a curve of genus $\g$ and $s<n$, the Riemann-Roch theorem gives dimension $k\geq s+1-\g$, and the minimum distance is at least $n-s\geq n-k+1-\g$. The constructions of Tsfasman et al.~\cite{TVZ82} and Garcia and Stichtenoth~\cite{GS96} provide curves with many rational points relative to their genus. Using such curves, one can construct codes of arbitrarily large length with relative distance within any positive constant of $1-R$, over a field whose size is independent of the code length. This makes AG codes a natural family in which to seek good list decoding guarantees over a constant alphabet.

\paragraph{List decoding capacity.}
A basic question in coding theory is how many errors can be corrected for a given code rate. By the Singleton bound, a code of rate $R$ cannot uniquely correct more than a fraction $(1-R)/2$ of errors in the worst case. List decoding~\cite{Elias57} allows the decoder to output all codewords within a given Hamming distance from a received word. When additional information about the transmitted message is available, a small list of candidates may suffice to identify the transmitted codeword.

For any $0<R<1$ and $0<\varepsilon<1-R$, random codes of rate $R$ over sufficiently large constant alphabets are list decodable from a fraction $1-R-\varepsilon$ of errors with list size $O(1/\varepsilon)$~\cite{BDGZ25}. List decoding beyond radius $1-R$ by any positive constant requires lists of size exponential in $n$. Thus, list decoding can nearly double the maximum fraction of adversarial errors that unique decoding can tolerate at a given rate. The goal is to approach this radius with explicit codes, a small alphabet, a small list size and an efficient list decoding algorithm. Codes based on expander graphs are now known to achieve list decoding capacity over constant alphabets with list size $O(1/\varepsilon)$ and polynomial-time decoding~\cite{JMST25}.

List decoding also has applications in computational complexity and cryptography, including hard-core predicates for one-way functions~\cite{GL89}, hardness amplification and pseudorandom generators~\cite{STV01}, randomness extractors~\cite{Tre01,GUV09}, and the analysis of succinct proof systems~\cite{BBHR18,BCIKS23}.
List decoding of AG codes and their variants has been used in traitor tracing~\cite{SSW03} and robust secret sharing~\cite{CDDFS15,Che19}. AG codes have also been used in secure multiparty computation~\cite{CC06} and interactive oracle proofs of proximity~\cite{BLNR22}. Recent work has studied proximity gaps for one-point AG codes~\cite{LXYZ26}.

Sudan~\cite{Sud97} gave an efficient algorithm for decoding RS codes beyond half the minimum distance at low rates, which Shokrollahi and Wasserman~\cite{SW99} extended to AG codes. Guruswami and Sudan~\cite{GS99} improved the algorithms for RS and AG codes, reaching the Johnson radius $1-\sqrt{R}$ for RS codes asymptotically. There is a substantial gap between this radius and $1-R$ for every $0<R<1$.

\paragraph{List decoding RS codes.}
For random evaluation points, Brakensiek et al.~\cite{BGM24} proved that RS codes achieve list decoding capacity with list size $O(1/\varepsilon)$ over fields of size exponential in $n$. Guo and Zhang~\cite{GZ23} reduced the field size to $O(n^2)$ for fixed $\varepsilon$, and Alrabiah et al.~\cite{AGGLZ25} further reduced it to $O(n)$. These results give small lists but no efficient algorithm to find them at radius $1-R-\varepsilon$.

Several recent works have given efficient list decoding algorithms for RS codes. Brakensiek et al.~\cite{BCPZZ26} gave a deterministic polynomial-time list decoding algorithm that works for every choice of distinct evaluation points over prime fields of size proportional to $n$, with a sufficiently large constant of proportionality. The list size is polynomial in $n$ for fixed $R$ and $\varepsilon$. Jeronimo~\cite{Jer26RS} extended the guarantee to any prime field $\F_p$ with $p\geq n$ for sufficiently large $n$, with list size at most $n^{O_\varepsilon(1)}$ and a deterministic algorithm using $p^{O_\varepsilon(1)}$ field operations.

For explicitly chosen evaluation points, Alrabiah et al.~\cite{AGG26} constructed RS codes over extension fields of size polynomial in $n$ with deterministic polynomial-time list decoding at radius $1-R-\varepsilon$ and list size $O((1-R)/\varepsilon)$. Yuan and Zhu~\cite{YZ26RS} obtained explicit RS codes over prime fields of size linear in $n$ with list size at most $\floor{(1-R)/\varepsilon}$ and deterministic polynomial-time decoding, for fixed $R$ and $\varepsilon$. Thus, for suitable evaluation points, RS codes can achieve capacity with small lists and efficient decoding. However, their field size still has to grow with the code length.

\paragraph{List decoding AG codes over constant alphabets.}
An important goal for AG codes is to achieve list decoding capacity over a constant alphabet. Guruswami~\cite{Gur10} constructed folded AG codes from cyclotomic function fields that achieve list decoding capacity over alphabets of size polylogarithmic in $n$. Guruswami and Xing~\cite{GX15} later obtained folded AG codes over constant alphabets using narrow ray class fields, with a list size bound of $n^{O(1/\varepsilon^2)}$. Their list decoding algorithm runs in polynomial time given suitable precomputed information about the function field.

To reduce the list size further, Guruswami and Xing~\cite{GX12,GX13,GX22} developed list decoding algorithms for folded AG codes and for AG codes whose evaluation points are rational over a subfield. Their constructions of codes with small lists restrict the set of allowed messages, for example using subspace designs~\cite{GX13,GK16}. Their randomized construction of folded AG subcodes achieves list size $O(1/\varepsilon)$ for fixed $R$~\cite{GX22}. Guo and Ron-Zewi~\cite{GRZ22} obtained an explicit construction of AG subcodes with constant alphabet and constant list size, using a linear subspace of the Riemann-Roch message space over a subfield of the alphabet field. The alphabet size is $(1/\varepsilon)^{O(1/\varepsilon^2)}$ and the list size is at most $\exp(\operatorname{poly}(1/\varepsilon))$. These subcodes can be list decoded in polynomial time for fixed $\varepsilon$.

Brakensiek et al.~\cite{BDGZ25} showed that randomly punctured AG codes can achieve list decoding capacity with list size $O(1/\varepsilon)$ over fields of size $\exp(O(1/\varepsilon^2))$. They in fact proved an average radius list decoding bound. Their codes use the entire Riemann-Roch message space and retain linearity over the alphabet field. Their evaluation points are chosen randomly, and they ask whether randomly punctured AG codes admit efficient list decoding algorithms up to capacity.

This leads us to the following question.

\begin{quote}
\emph{For any prime characteristic and fixed $R$ and $\varepsilon$, can one explicitly construct one-point AG codes of arbitrarily large length over a fixed finite field that can be list decoded from a fraction $1-R-\varepsilon$ of errors in deterministic polynomial time with list size $O((1-R)/\varepsilon)$, using the entire Riemann-Roch message space?}
\end{quote}

\paragraph{Our result.}
We show that by choosing suitable curves and evaluation points, one can construct one-point AG codes achieving list decoding capacity over a fixed finite field without restricting the Riemann-Roch message space.

\begin{thm}[Informal]\label{thm:main-informal}
Fix a prime $p$ and $0<\varepsilon<1$. There exist a power $q$ of $p$ and a positive integer $m$, depending only on $p$ and $\varepsilon$, with $q^m=p^{O_\varepsilon(1)}$, such that for every sufficiently large integer $n$ and every integer $1\leq k<(1-\varepsilon)n$, we can construct a one-point AG code over $\F_{q^m}$ of length $n$, dimension $k$ and rate $R=k/n$. The code can be list decoded from a fraction $1-R-\varepsilon$ of errors with list size at most $\floor{2(1-R)/\varepsilon}$. For fixed $p$ and $\varepsilon$, both construction and list decoding take deterministic time polynomial in $n$.
\end{thm}

Theorems~\ref{thm:explicit-construction} and~\ref{thm:running-time} give the formal statements of our result. The explicit RS codes of Alrabiah et al.~\cite{AGG26} achieve list decoding capacity with list size $O((1-R)/\varepsilon)$ over alphabets of size polynomial in $n$. Our AG codes achieve the same order of list size over a fixed finite field. By the generalized Singleton bound~\cite[Theorem~1.2]{ST19full}, for fixed $R$ and $\varepsilon$, the constant list size of a family of codes of rate $R$ at radius $1-R-\varepsilon$ is at least $(1-R-\varepsilon)/\varepsilon$ as $n$ tends to infinity. Thus, for fixed $R$, our list size is optimal up to a constant factor as $\varepsilon$ tends to zero.

Brakensiek et al.~\cite{BDGZ25} showed that randomly punctured AG codes over alphabets of constant size achieve list decoding capacity with list size $O(1/\varepsilon)$. Our result gives an explicit construction of AG codes with these guarantees, together with a deterministic polynomial-time list decoding algorithm.

Our approach builds on the ideas of Alrabiah et al.~\cite{AGG26}, but several key steps in their method do not directly extend to AG codes over a fixed finite field. We describe these difficulties and our solutions in the technical overview below.

\subsection{Technical overview}\label{subsec:technical-overview}

We first prove the list size bound and give a list decoding algorithm under suitable conditions on the curve and evaluation points. We then construct such curves and points over a fixed finite field.

\paragraph{The code and the evaluation points.}
Fix $p,\varepsilon,q,m$ as in Theorem~\ref{thm:main-informal}, and let $\eta=\varepsilon/2$. Let $\mathcal{X}$ be a curve of genus $\g$ over $\F_q$ with a rational point $P_\infty$ over $\F_q$. Our code has message space $\cL_{q^m}(sP_\infty)$ of dimension $k$ and distinct evaluation points $P_1,\ldots,P_n$ over $\F_{q^m}$ other than $P_\infty$. Our construction gives $0\leq s<n$, $\g\leq\varepsilon n/4$ and $s\leq k+\g-1$. Fix a received word $\mathbf{y}=(y_1,\ldots,y_n)\in\F_{q^m}^n$.

We impose two conditions on the evaluation points, following the method of \cite{AGG26}. Let $Q_i$ be the closed point of $\mathcal{X}$ over $\F_q$ corresponding to the Frobenius orbit of $P_i$. We require that the $Q_i$ are pairwise distinct and that $D\leq\deg Q_i\leq2D$, where $D$ depends only on $\varepsilon$. Thus, for any integer $h\geq0$, a nonzero function in $\cL_q(hP_\infty)$ vanishes at at most $h/D$ evaluation points, since each such zero contributes at least $D$ to the degree of its zero divisor. We also require generators $\sigma_1,\ldots,\sigma_a$ of $\Gal(\F_{q^m}/\F_q)$, each moving at most $\ceil{n/a}$ evaluation points, where $a$ depends only on $\varepsilon$. These automorphisms extend to $\F_{q^m}(\mathcal{X})$ by fixing $\F_q(\mathcal{X})$. See Section~\ref{sec:list-size-bound} for the precise conditions.

\paragraph{List size bound.}
Let $R=k/n$ and $L=\floor{2(1-R)/\varepsilon}$. Suppose that a set $S$ consists of $L+1$ distinct message functions, each satisfying $f(P_i)=y_i$ at at least $k+\varepsilon n$ positions. Writing $S_i=\{f\in S:f(P_i)=y_i\}$, we seek a contradiction by proving $\sum_{i=1}^n|S_i|<(L+1)(k+\varepsilon n)$.

To obtain a list size of order $1/\varepsilon$, Alrabiah et al.~\cite[Definition~4.1 and Theorem~4.2]{AGG26} establish a subspace design property. Their proof requires a bound on the zeros of nonzero polynomials in certain spaces of bounded dimension, allowing a different polynomial to be chosen at each evaluation point. Their construction of points satisfying this condition requires a base field whose size grows with $n$. We avoid this difficulty by working directly with the $L+1$ functions in $S$.

For each subset $\{f_0,\ldots,f_j\}\subseteq S$ with $j\geq1$ such that $f_1-f_0,\ldots,f_j-f_0$ are linearly independent over $\F_q(\mathcal{X})$, we expand these differences in a basis of $\F_{q^m}$ over $\F_q$ and select one nonzero $j\times j$ minor of the coefficient matrix. We exclude only the positions at which one of these selected minors vanishes. There are at most $2^{L+1}$ such minors. Since each minor belongs to $\cL_q(LsP_\infty)$ and $L\leq2/\varepsilon$, we can choose $D$ sufficiently large in terms of $\varepsilon$ so that the remaining set $I$ contains at least $n-\eta n/4$ positions. At every position in $I$, the corresponding coefficient matrices retain their ranks.

We then use the determinant argument of \cite[Proposition~4.3]{AGG26} to bound the sum, over $i\in I$, of the dimensions of the spaces spanned by the differences of functions in $S_i$. Using the partition lemma of Chen and Zhang~\cite[Lemma~2.18]{CZ25} and the counting argument of Yuan and Zhu~\cite[proof of Theorem~3.2]{YZ26RS}, we convert these dimension bounds into an upper bound on $\sum_{i\in I}|S_i|$. Including the agreements at the discarded positions gives the desired upper bound on $\sum_{i=1}^n|S_i|$. This proves the list size bound without establishing the full subspace design property. See Theorem~\ref{thm:list-size} for the proof.

\paragraph{List decoding algorithm.}
Since $s+\g+1+\eta n\leq k+\varepsilon n$, it suffices to find all $f\in\cL_{q^m}(sP_\infty)$ with at least $s+\g+1+\eta n$ equalities $f(P_i)=y_i$ and then check the distances of their codewords from $\mathbf{y}$. Following the interpolation argument of \cite[Lemma~5.4]{AGG26}, we use Galois automorphisms to obtain an $\F_q(\mathcal{X})$-linear space $A\subseteq\F_{q^m}(\mathcal{X})$ of dimension $d\leq\ceil{8/\varepsilon}-1$ containing all these functions (Theorem~\ref{thm:linear-space}).

A low-dimensional space over $\F_q(\mathcal{X})$ may still contain many message functions. To find them, we first represent each message by $d$ functions with bounded pole orders. Alrabiah et al.~\cite[Lemma~6.9]{AGG26} use a reduced polynomial basis such that the degree of a message polynomial equals the maximum degree of the terms in its basis expansion. This allows them to bound the degree of each coefficient polynomial. In our setting, the ring of functions with no poles outside $P_\infty$ need not be a principal ideal domain, and the corresponding module need not even have a basis over this ring. Thus, the reduced basis argument does not directly extend to AG codes.

We instead choose the unknown functions from the expansion in a basis $e_1,\ldots,e_m$ of $\F_{q^m}$ over $\F_q$. Write $f=\sum_{j=1}^m f_je_j$ with $f_j\in\cL_q(sP_\infty)$. Since $A$ has dimension $d$, we can select $d$ coefficient positions so that every $f_j$ is a fixed linear combination of the corresponding functions $z_1,\ldots,z_d$ over $\F_q(\mathcal{X})$. Thus, these functions uniquely determine $f$ and already belong to $\cL_q(sP_\infty)$. At all but a small fraction of the positions, $f(P_i)=y_i$ is equivalent to a system of affine linear equations in $z_1(P_i),\ldots,z_d(P_i)$ over the residue field $\kappa(Q_i)$ of $Q_i$.

We find these unknown functions by imposing polynomial equations on them. For a sufficiently large integer $T$ depending only on $d$ and $\varepsilon$, let $\mathbf{m}(\mathbf{z})$ be the row vector of all $v=\binom{d+T}{d}$ monomials of total degree at most $T$ evaluated at $\mathbf{z}=(z_1,\ldots,z_d)^T$, ordered by increasing total degree. For a polynomial $H$ of total degree at most $T$ in formal variables $\mathbf{Z}=(Z_1,\ldots,Z_d)^T$, let $[H]$ be its coefficient column vector in the same order. Then $H(\mathbf{z})=\mathbf{m}(\mathbf{z})[H]$.

Alrabiah et al.~\cite[Lemma~6.11]{AGG26} repeatedly enlarge the space of polynomial relations to keep its basis coefficients of bounded degree. In our setting, linear combinations over $\F_q(\mathcal{X})$ may introduce poles outside $P_\infty$, and removing these poles may increase the pole orders at $P_\infty$. Instead of repeatedly constructing such a basis of relations, we start with $W=\cL_q(TsP_\infty)^v$ containing all the required monomial vectors and only take subspaces over $\F_q$. The pole order bound $Ts$ thus remains unchanged.

Let $M$ have rows chosen from $W$ forming a basis of its span over $\F_q(\mathcal{X})$. Choose an auxiliary closed point $Q^*$ of sufficiently large degree (in particular, $\deg Q^*>vTs$), distinct from $P_\infty$ and the $Q_i$. By Lemma~\ref{lem:rank-preservation}, evaluation at $Q^*$ preserves the ranks of matrices with rows in $W$. Our goal is to decrease $\rank M(Q^*)$ while retaining each required monomial vector in at least one of the resulting subspaces. If the column of $M(Q^*)$ for the monomial $1$ is zero, we discard $W$. Otherwise, we select independent columns greedily in monomial order. Let $\mathcal{P}_j$ be the selected monomials of degree at most $j$ and set $b_j=|\mathcal{P}_j|$ for $0\leq j\leq T$. By Lemma~\ref{lem:choice-t}, we can choose $1\leq t\leq T$ with $b_t-b_{t-1}\leq\eta b_t/16$.

To find new polynomial relations, Alrabiah et al.~\cite[Lemma~6.15 and Theorem~6.18]{AGG26} first try interpolation. When interpolation fails, they solve polynomial equations over extensions of a rational function field. Their factorization algorithm has a polynomial-time bound for fixed extension degree~\cite[Lemma~A.1]{AGG26}, whereas our function field has degree growing with $n$ over the underlying rational function field. We avoid this difficulty by reversing the two steps: first test for a product relation at $Q^*$, and use its absence to guarantee that interpolation succeeds unless the message can already be recovered.

Over the algebraic closure of the residue field $\kappa(Q^*)$, we seek nonzero polynomials $\ell,G$ using only monomials in $\mathcal{P}_1,\mathcal{P}_{t-1}$, respectively, such that $M(Q^*)[\ell G]=\mathbf{0}$. Unlike \cite[Theorem~6.18]{AGG26}, we need only one nonzero $G$ for a nonzero $\ell$, rather than many linearly independent choices of $G$. If such a pair exists, every monomial vector $\mathbf{m}(\mathbf{z})\in W$ satisfies $\ell(\mathbf{z}(Q^*))G(\mathbf{z}(Q^*))=0$. We replace $W$ by two subspaces of smaller rank defined by the equations $\mathbf{w}(Q^*)[\ell]=0$ and $\mathbf{w}(Q^*)[G]=0$, respectively, for $\mathbf{w}\in W$ (Lemma~\ref{lem:product-branch}).

If no such pair exists at $Q^*$, we need the same conclusion at most evaluation points. Lemma~\ref{lem:polynomial-zero} turns the absence of a common zero of the equations for the two nonzero factors into the solvability of a linear system. By rank preservation at $Q^*$, its coefficient and augmented matrices have equal ranks over $\F_q(\mathcal{X})$. A nonzero maximal minor $J$ of the coefficient matrix ensures that these ranks remain equal wherever $J(P_i)\neq0$. Thus, the product system at $P_i$ also has no common zero over the algebraic closure of $\kappa(Q_i)$ (Lemma~\ref{lem:local-product}). Since $J$ has no poles outside $P_\infty$ and pole order $O_\varepsilon(s)$ there, the zeros of $J$ and the other selected minors account for at most $\eta n/8$ positions for sufficiently large $D$. We discard these positions.

If at least $s+1$ remaining positions satisfy $M(P_i)[H]=\mathbf{0}$ for every affine linear polynomial $H$ in the system for $f(P_i)=y_i$, we recover and check the unique possible message function, if it exists. Otherwise, at each remaining position $i$ where this test fails, we choose a nonzero affine linear polynomial $\ell_i$ using monomials in $\mathcal{P}_1$ over $\kappa(Q_i)$ that satisfies $\ell_i(\mathbf{z}(P_i))=0$ whenever $f(P_i)=y_i$ and $\mathbf{m}(\mathbf{z})\in W$.

We seek a nonzero polynomial $E(\mathbf{Z})$ using monomials in $\mathcal{P}_t$ with coefficients in a suitable Riemann-Roch space over $\F_q$. At each of these positions we require
\[
    M(P_i)[E(P_i,\mathbf{Z})]=M(P_i)[\ell_iG_i]
\]
for some polynomial $G_i$ over $\kappa(Q_i)$ using monomials in $\mathcal{P}_{t-1}$, where $E(P_i,\mathbf{Z})$ is obtained by evaluating the coefficients of $E$ at $P_i$. The absence of a product relation makes the $b_{t-1}$ vectors $M(P_i)[\ell_i N]$, $N\in\mathcal{P}_{t-1}$, linearly independent. They lie in the space spanned by the $b_t$ columns corresponding to $\mathcal{P}_t$, so each position imposes only $b_t-b_{t-1}$ linear equations over $\kappa(Q_i)$ (Lemma~\ref{lem:interpolation-constraints}). By the choice of $t$ and the Riemann-Roch theorem, a nonzero $E$ exists. Counting zeros gives $E(\mathbf{z})=0$ for every required message represented in $W$. The choice of $Q^*$ ensures that $E(Q^*,\mathbf{Z})$ is nonzero. Since it uses only selected monomials, imposing $\mathbf{w}(Q^*)[E(Q^*,\mathbf{Z})]=0$ on $W$ decreases the rank while retaining all required vectors (Lemma~\ref{lem:interpolation-update}).

Thus, each step either finishes processing $W$ or replaces it by one or two subspaces of smaller rank. Since the initial rank is $v$, at most $2^{v+1}-1$ spaces are processed, independently of $n$. See Theorem~\ref{thm:list-decoding} for the correctness of the algorithm.

\paragraph{Explicit construction.}
It remains to construct curves and evaluation points satisfying the above conditions with $q$ and $m$ independent of $n$. In \cite[Theorem~7.1]{AGG26}, each group of evaluation points is obtained by translating an element by elements of the base field, so its size is limited by the size of the base field. We overcome this restriction by using the Garcia-Stichtenoth tower~\cite{GS96} to obtain arbitrarily many rational points over a fixed finite field, and a Kummer extension to obtain sufficiently many closed points of the required degrees. By selecting evaluation points from distinct Frobenius orbits and grouping them according to their degrees, we obtain the required Galois generators. The full construction, including the genus bound, is given in Section~\ref{sec:explicit-construction}. The polynomial-time guarantees for construction and list decoding are proved in Section~\ref{sec:polynomial-time}.

\subsection{Organization}

Section~\ref{sec:prelims} introduces the necessary definitions and preliminary results. Section~\ref{sec:list-size-bound} finds a low-dimensional linear space containing all candidate message functions and proves the list size bound. Section~\ref{sec:list-decoding} gives the list decoding algorithm. Section~\ref{sec:explicit-construction} constructs the curves and evaluation points, and Section~\ref{sec:polynomial-time} proves that both construction and list decoding take deterministic polynomial time.

\paragraph{AI Disclosure}

The authors used ChatGPT to assist in developing the proofs and polishing the writing of this paper. The authors take full responsibility for the correctness of all proofs and results, as well as the entire content of the paper.

\section{Preliminaries}\label{sec:prelims}
\paragraph{Notation.}
For a positive integer $n$, write $[n]=\{1,\ldots,n\}$. For a prime power $q$ and a positive integer $m$, let $\F_q$ be the finite field with $q$ elements and $\F_{q^m}$ its extension of degree $m$. Write $\F_q^*=\F_q\setminus\{0\}$. For any field $F$, let $\overline{F}$ denote its algebraic closure. All logarithms are natural unless a base is specified.

We use the graded lexicographic order $\prec$ on nonnegative integer vectors. For two distinct vectors $\mathbf{w},\mathbf{w}'\in\Z_{\geq0}^t$, write $\mathbf{w}'\prec\mathbf{w}$ if $\sum_{j=1}^t w'_j<\sum_{j=1}^t w_j$, or if the two sums are equal and $w'_j<w_j$ at the first index $j$ with $w'_j\neq w_j$. We order monomials $Z_1^{w_1}\cdots Z_t^{w_t}$ by their exponent vectors $\mathbf{w}$ under $\prec$.

\paragraph{List decoding.}
Let $F$ be a finite field. The Hamming distance between $\mathbf{x},\mathbf{y}\in F^n$ is $d_H(\mathbf{x},\mathbf{y})=|\{i\in[n]:x_i\neq y_i\}|$. For $0\leq\delta\leq1$ and a positive integer $L$, a code $\cC\subseteq F^n$ is $(\delta,L)$-list-decodable if, for every $\mathbf{y}\in F^n$, we have $|\{\mathbf{c}\in\cC:d_H(\mathbf{c},\mathbf{y})\leq\delta n\}|\leq L$. Given a received word $\mathbf{y}\in F^n$, a list decoding algorithm at radius $\delta$ outputs all codewords $\mathbf{c}\in\cC$ satisfying $d_H(\mathbf{c},\mathbf{y})\leq\delta n$.

\subsection{Curves and function fields}\label{subsec:curves}

Let $\mathcal{X}$ be a smooth projective geometrically irreducible curve of genus $\g$ over $\F_q$. For a positive integer $m$, denote by $\mathcal{X}(\F_{q^m})$ the set of rational points of $\mathcal{X}$ over $\F_{q^m}$ and by $\F_{q^m}(\mathcal{X})$ the function field of $\mathcal{X}$ over $\F_{q^m}$. Fix a rational point $P_\infty\in\mathcal{X}(\F_q)$. We refer to \cite[Chapters~1 and~3]{Stichtenoth09} for the following facts about algebraic function fields.

\paragraph{Closed points and divisors.}
A closed point $Q$ of $\mathcal{X}$ over $\F_q$ corresponds to an orbit of the $q$-th power Frobenius map on $\mathcal{X}(\overline{\F}_q)$. The degree $\deg Q$ is the number of points in this orbit. In particular, $Q$ is rational over $\F_q$ if and only if $\deg Q=1$. Let $\kappa(Q)$ denote the residue field of $Q$, which is isomorphic to $\F_{q^{\deg Q}}$. For any $f\in\F_q(\mathcal{X})$ with no pole at $Q$, we have $f(Q)\in\kappa(Q)$.

If $P\in\mathcal{X}(\F_{q^m})$ belongs to the orbit corresponding to $Q$, then $\deg Q$ divides $m$. By choosing $P$, we identify $\kappa(Q)$ with the subfield $\F_{q^{\deg Q}}$ of $\F_{q^m}$. Under this identification, $f(P)=f(Q)$ for every $f\in\F_q(\mathcal{X})$ with no pole at $Q$. In particular, $f(P)=0$ if and only if $f(Q)=0$. We evaluate a vector or matrix of functions at a point by evaluating each of its entries.

For a divisor $\sum_Q a_QQ$ on $\mathcal{X}$, its degree is $\sum_Q a_Q\deg Q$. For a nonzero function $f\in\F_q(\mathcal{X})$, let $(f)_0$ and $(f)_\infty$ denote its zero and pole divisors, respectively. The coefficients of these divisors are the orders of the zeros and poles of $f$ at the corresponding closed points. We have $\deg(f)_0=\deg(f)_\infty$. Moreover, if $f$ is nonconstant, then $[\F_q(\mathcal{X}):\F_q(f)]=\deg(f)_\infty$.

\paragraph{Riemann-Roch spaces.}
For a nonnegative integer $h$, let $\cL_q(hP_\infty)$ be the $\F_q$-linear space of functions in $\F_q(\mathcal{X})$ with no poles outside $P_\infty$ and pole order at most $h$ at $P_\infty$, including the zero function. Define $\cL_{q^m}(hP_\infty)$ similarly over $\F_{q^m}$.

By the Riemann-Roch theorem, $\dim_{\F_q}\cL_q(hP_\infty)\geq h+1-\g$, with equality if $h>2\g-2$. Since $P_\infty$ is rational, we have $\dim_{\F_q}\cL_q((h+1)P_\infty)-\dim_{\F_q}\cL_q(hP_\infty)\leq1$. Together with $\cL_q(0)=\F_q$, this gives $\dim_{\F_q}\cL_q(hP_\infty)\leq h+1$.

For any nonzero $f\in\cL_q(hP_\infty)$, we have $\deg(f)_0=\deg(f)_\infty\leq h$. Moreover, if $f_1\in\cL_q(hP_\infty)$ and $f_2\in\cL_q(h'P_\infty)$ for nonnegative integers $h,h'$, then $f_1f_2\in\cL_q((h+h')P_\infty)$. The same properties hold over $\F_{q^m}$. In particular, a nonzero function in $\cL_{q^m}(hP_\infty)$ has at most $h$ distinct zeros in $\mathcal{X}(\F_{q^m})$.

\paragraph{Constant field extensions.}
Let $e_1,\ldots,e_m$ be a basis of $\F_{q^m}$ over $\F_q$. Since $\mathcal{X}$ is geometrically irreducible, $e_1,\ldots,e_m$ also form a basis of $\F_{q^m}(\mathcal{X})$ over $\F_q(\mathcal{X})$. Thus, every $f\in\F_{q^m}(\mathcal{X})$ can be uniquely written as
\begin{equation}\label{eq:constant-basis}
    f=\sum_{j=1}^m c_je_j,
\end{equation}
where $c_j\in\F_q(\mathcal{X})$ for every $j\in[m]$.

For every nonnegative integer $h$, a basis of $\cL_q(hP_\infty)$ over $\F_q$ is also a basis of $\cL_{q^m}(hP_\infty)$ over $\F_{q^m}$. Hence, by expanding the coefficients in this basis using $e_1,\ldots,e_m$, we see that $f\in\cL_{q^m}(hP_\infty)$ if and only if $c_j\in\cL_q(hP_\infty)$ for every $j\in[m]$ in \eqref{eq:constant-basis}.

The Galois group $\Gal(\F_{q^m}/\F_q)$ is cyclic and generated by the Frobenius automorphism $c\mapsto c^q$. Each $\sigma\in\Gal(\F_{q^m}/\F_q)$ extends to an automorphism of $\F_{q^m}(\mathcal{X})$ fixing $\F_q(\mathcal{X})$ by setting $\sigma(f)=\sum_{j=1}^m c_j\sigma(e_j)$ in \eqref{eq:constant-basis}. In particular, $\Gal(\F_{q^m}(\mathcal{X})/\F_q(\mathcal{X}))$ is isomorphic to $\Gal(\F_{q^m}/\F_q)$.

For $P\in\mathcal{X}(\F_{q^m})$, let $\sigma(P)$ be the point obtained by applying $\sigma$ to the coordinates of $P$. For any $f\in\F_{q^m}(\mathcal{X})$ with no pole at $P$, we have $(\sigma(f))(\sigma(P))=\sigma(f(P))$. In particular, if $\sigma(P)=P$, then $(\sigma(f))(P)=\sigma(f(P))$. Since $\sigma(P_\infty)=P_\infty$, we have $\sigma(f)\in\cL_{q^m}(hP_\infty)$ for every $f\in\cL_{q^m}(hP_\infty)$.

The proof of \cite[Lemma~2.20]{AGG26} also applies to constant field extensions of algebraic function fields and gives the following lemma.

\begin{lemma}\label{lem:galois}
Let $\sigma_1,\ldots,\sigma_a$ generate $\Gal(\F_{q^m}/\F_q)$ and let $u_1,\ldots,u_r\in\F_{q^m}(\mathcal{X})$ be linearly independent over $\F_q(\mathcal{X})$. Then some $\tau_1,\ldots,\tau_r\in\Gal(\F_{q^m}/\F_q)$ satisfy $\det((\tau_i(u_j))_{i,j\in[r]})\neq0$. Moreover, each $\tau_i$ is a product of powers of at most $\log_2 r$ distinct generators from $\sigma_1,\ldots,\sigma_a$. The automorphisms $\tau_1,\ldots,\tau_r$ can be found using at most $1+ar$ matrix rank computations over $\F_{q^m}(\mathcal{X})$.
\end{lemma}

\begin{proof}
Let $\sigma$ be the Frobenius automorphism $c\mapsto c^q$ on $\F_{q^m}$, extended to $\F_{q^m}(\mathcal{X})$ as above. Its fixed field is $\F_q(\mathcal{X})$. By \cite[Lemma~3.3]{GXY17full}, the linear independence of $u_1,\ldots,u_r$ over this field gives $\det((\sigma^{i-1}(u_j))_{i,j\in[r]})\neq0$. Thus, the matrix with rows $(\tau(u_1),\ldots,\tau(u_r))$ for $\tau\in\Gal(\F_{q^m}/\F_q)$ has rank $r$.

Apply the algorithm in the proof of \cite[Lemma~2.20]{AGG26} to select $r$ linearly independent rows indexed by $\tau=\sigma_1^{w_1}\cdots\sigma_a^{w_a}$. Since the generators commute and preserve linear dependence, the same proof shows that decreasing any of the exponents while keeping them nonnegative gives another selected row. Thus, if $b$ exponents are nonzero, setting each of them to either $0$ or $1$ gives $2^b$ selected exponent vectors, so $b\leq\log_2 r$. The algorithm tests the zero vector and at most $a$ vectors obtained from each selected vector by increasing one entry by one. This gives at most $1+ar$ rank tests.
\end{proof}

\subsection{One-point AG codes}\label{subsec:one-point-codes}

Let $P_1,\ldots,P_n$ be distinct points in $\mathcal{X}(\F_{q^m})\setminus\{P_\infty\}$ and let $s$ be a nonnegative integer. The one-point AG code obtained by evaluating functions in $\cL_{q^m}(sP_\infty)$ at $P_1,\ldots,P_n$ is
\[
    \cC=\{(f(P_1),\ldots,f(P_n)):f\in\cL_{q^m}(sP_\infty)\}
    \subseteq\F_{q^m}^n.
\]
If $s<n$, the evaluation map is injective since every nonzero function in $\cL_{q^m}(sP_\infty)$ has at most $s$ distinct zeros. Thus, $\cC$ has length $n$, dimension $k=\dim_{\F_{q^m}}\cL_{q^m}(sP_\infty)$ and rate $R=k/n$. By the Riemann-Roch theorem, $k\geq s+1-\g$, or equivalently, $s\leq k+\g-1$.

For each $i\in[n]$, let $Q_i$ be the closed point of $\mathcal{X}$ over $\F_q$ corresponding to the Frobenius orbit of $P_i$. Then $\deg Q_i\mid m$, and we identify $\kappa(Q_i)$ with the subfield $\F_{q^{\deg Q_i}}$ of $\F_{q^m}$ via evaluation at $P_i$.

Suppose that $Q_1,\ldots,Q_n$ are pairwise distinct. For every nonzero $f\in\cL_q(hP_\infty)$, we have $\sum_{i\in[n]:\,f(P_i)=0}\deg Q_i\leq h$, since each closed point $Q_i$ with $f(P_i)=0$ occurs in $(f)_0$. For every nonzero $f\in\cL_{q^m}(hP_\infty)$, we have $|\{i\in[n]:f(P_i)=0\}|\leq h$, regardless of whether the $Q_i$ are pairwise distinct.

Given a received word $\mathbf{y}\in\F_{q^m}^n$, finding all codewords at Hamming distance at most $\delta n$ from $\mathbf{y}$ is equivalent to finding all functions $f\in\cL_{q^m}(sP_\infty)$ satisfying $|\{i\in[n]:f(P_i)=y_i\}|\geq(1-\delta)n$.

\subsection{Polynomial equations}\label{subsec:polynomial-equations}

We use the following special case of \cite[Lemma~6.16]{AGG26} in Sections~\ref{sec:list-decoding} and~\ref{sec:polynomial-time}.

\begin{lemma}\label{lem:polynomial-zero}
Let $F$ be a field and let $F_1,\ldots,F_b\in F[Y_1,\ldots,Y_u]$ be polynomials of total degree at most two, where $b,u\geq1$. Then $F_1,\ldots,F_b$ have no common zero in $\overline{F}^u$ if and only if there exist polynomials $H_1,\ldots,H_b\in F[Y_1,\ldots,Y_u]$ of total degree at most $2\cdot6^u$ such that $\sum_{j=1}^b H_jF_j=1$.
\end{lemma}

Since each $H_jF_j$ has total degree at most $2\cdot6^u+2$, comparing the coefficients of all monomials of total degree at most $2\cdot6^u+2$ in $\sum_{j=1}^b H_jF_j=1$ gives a linear system over $F$ in the unknown coefficients of $H_1,\ldots,H_b$. By Lemma~\ref{lem:polynomial-zero}, this linear system has a solution if and only if $F_1,\ldots,F_b$ have no common zero in $\overline{F}^u$.

\subsection{The Garcia-Stichtenoth tower}\label{subsec:gs-tower}

In this subsection, let $\rho$ be a prime power and set $q=\rho^2$. The Garcia-Stichtenoth tower~\cite{GS96} over $\F_q$ is a sequence of function fields $\mathcal{F}_0\subseteq\mathcal{F}_1\subseteq\cdots$ defined as follows. Let $\mathcal{F}_0=\F_q(x_0)$, where $x_0$ is transcendental over $\F_q$. For each $i\geq0$, let $\mathcal{F}_{i+1}=\mathcal{F}_i(x_{i+1})$, where $x_{i+1}$ satisfies
\[
    x_{i+1}^{\rho}+x_{i+1}=\frac{x_i^\rho}{x_i^{\rho-1}+1}.
\]
For a function field $F$, write $\g(F)$ for its genus.

We use the following properties of the Garcia-Stichtenoth tower from \cite[Section~7.4]{Stichtenoth09} and \cite[Section~3.1]{BP14}. For the degree over $\F_q(x_0)$ and the genus bound, see also \cite[Lemma~2.15]{GRSZ26}, where $F_{i+1}$ denotes our $\mathcal{F}_i$.

\begin{lemma}\label{lem:gs-tower}
For every integer $i\geq0$, the following hold.
\begin{enumerate}[label=(\roman*)]
    \item The extension $\mathcal{F}_{i+1}/\mathcal{F}_i$ is Galois of degree $\rho$. Its automorphisms are given by $x_{i+1}\mapsto x_{i+1}+c$ for $c\in\F_q$ with $c^\rho+c=0$. In particular, $[\mathcal{F}_i:\F_q(x_0)]=\rho^i$.

    \item The pole of $x_0$ in $\mathcal{F}_0$ is totally ramified in $\mathcal{F}_i$. The unique point above it is rational over $\F_q$, and $x_0$ has pole order $\rho^i$ at this point.

    \item For every $\alpha\in\F_q$ with $\alpha^\rho+\alpha\neq0$, the point $x_0=\alpha$ in $\mathcal{F}_0$ splits into $\rho^i$ distinct rational points in $\mathcal{F}_i$.

    \item $\g(\mathcal{F}_i)\leq\rho^{i+1}$.
\end{enumerate}
\end{lemma}

\section{List Size Bound}\label{sec:list-size-bound}
Fix $0<\varepsilon<1$, and let $\eta=\varepsilon/2$, $r=\ceil{4/\eta}$ and $a=\ceil{16\log_2 r/\eta}$. Consider the one-point AG code $\cC$ defined in Section~\ref{subsec:one-point-codes}. We assume that $q,m$ are independent of $n$, that $n\geq a$ and that the following conditions hold.
\begin{enumerate}[label=(\roman*)]
    \item\label{cond:genus} $\g\leq\eta n/2$ and $0\leq s<n$.
    \item\label{cond:degree} The closed points $Q_1,\ldots,Q_n$ are pairwise distinct, and $D\leq\deg Q_i\leq 2D$ for each $i\in[n]$, where $D$ is a positive integer to be chosen later.
    \item\label{cond:galois} There is a set of generators $\sigma_1,\ldots,\sigma_a$ of $\Gal(\F_{q^m}/\F_q)$ such that $|\{i\in[n]:\sigma_j(P_i)\neq P_i\}|\leq\ceil{n/a}$ for each $j\in[a]$.
    \item\label{cond:complexity} The Riemann-Roch bases, coordinates in these bases and function evaluations required in Sections~\ref{sec:list-size-bound} and~\ref{sec:list-decoding} can be computed deterministically in time polynomial in $n$. Addition, multiplication, inversion and Gaussian elimination over the function fields also take deterministic polynomial time for the functions used there.
\end{enumerate}
By condition~\ref{cond:genus}, the code has dimension $k=\dim_{\F_{q^m}}\cL_{q^m}(sP_\infty)$ and rate $R=k/n$. Section~\ref{sec:explicit-construction} gives a concrete choice of $D$ depending only on $\eta$ and constructs a code satisfying conditions~\ref{cond:genus}-\ref{cond:galois}. Section~\ref{sec:polynomial-time} verifies condition~\ref{cond:complexity}.

Given a received word $\mathbf{y}=(y_1,\ldots,y_n)\in\F_{q^m}^n$, our goal is to find all $f\in\cL_{q^m}(sP_\infty)$ satisfying $|\{i\in[n]:f(P_i)=y_i\}|\geq s+\g+1+\eta n$. Since $s\leq k+\g-1$, condition~\ref{cond:genus} gives $s+\g+1+\eta n\leq k+2\g+\eta n\leq k+\varepsilon n$. Every codeword within Hamming distance $(1-R-\varepsilon)n$ of $\mathbf{y}$ therefore comes from a function with at least $s+\g+1+\eta n$ equalities $f(P_i)=y_i$. We find all these functions and retain their codewords whose Hamming distance from $\mathbf{y}$ is at most $(1-R-\varepsilon)n$.

We first bound the number of evaluation points moved by each automorphism in Lemma~\ref{lem:galois}. When we apply the lemma to $d\leq r$ linearly independent functions over $\F_q(\mathcal{X})$, each automorphism is a product of powers of at most $\log_2 d$ generators. It fixes every point fixed by all these generators. By condition~\ref{cond:galois} and the choice of $a$, the number of points it moves is at most
\[
    \ceil{n/a}\log_2 d\leq \frac{2n\log_2 r}{a}\leq\frac{\eta n}{8}.
\]

\begin{thm}\label{thm:linear-space}
Given $\mathbf{y}\in\F_{q^m}^n$, there exists an $\F_q(\mathcal{X})$-linear space $A\subseteq\F_{q^m}(\mathcal{X})$ satisfying the following properties:
\begin{enumerate}[label=(\roman*)]
    \item $\dim_{\F_q(\mathcal{X})}A\leq r-1$.
    \item $A$ has a basis over $\F_q(\mathcal{X})$ consisting of functions in $\cL_{q^m}(sP_\infty)$.
    \item Every $f\in\cL_{q^m}(sP_\infty)$ with $|\{i\in[n]:f(P_i)=y_i\}|\geq s+\g+1+\eta n$ belongs to $A$.
\end{enumerate}
Moreover, such a basis of $A$ can be computed deterministically in time polynomial in $n$.
\end{thm}

\begin{proof}
We adapt the interpolation argument of Alrabiah et al.~\cite[Lemma~5.4 and the proof of Theorem~5.2]{AGG26}. Let $K=\F_q(\mathcal{X})$. We start with $V=\cL_{q^m}(sP_\infty)$ as a linear space over $\F_q$ and let $A=\spa_K V$. Since $V$ contains the constants $e_1,\ldots,e_m$, initially $A=\F_{q^m}(\mathcal{X})$. In each iteration, we impose a linear equation on $V$ that keeps all the functions in (iii) and decreases $\dim_K A$.

Suppose that $\dim_K A\geq r$. Choose $u_1,\ldots,u_r\in V$ linearly independent over $K$. By Lemma~\ref{lem:galois}, we can find $\tau_1,\ldots,\tau_r$ such that $(\tau_i(u_j))_{i,j\in[r]}$ is nonsingular. Let $h=\g+\floor{\eta n/8}+\floor{n/r}$. We seek $v_1,\ldots,v_r\in\cL_{q^m}(hP_\infty)$, not all zero, satisfying
\[
    v_i(P_j)=0\quad\text{whenever }\tau_i(P_j)\neq P_j,\qquad
    \sum_{i=1}^r v_i(P_j)\tau_i(y_j)=0\quad\text{for every }j\in[n].
\]
Each $\tau_i$ moves at most $\floor{\eta n/8}$ evaluation points. Thus, writing the $v_i$ in a basis of $\cL_{q^m}(hP_\infty)$ gives at most $r\floor{\eta n/8}+n$ homogeneous linear equations over $\F_{q^m}$. By the Riemann-Roch theorem, there are at least $r(h+1-\g)>r\floor{\eta n/8}+n$ unknowns. Gaussian elimination therefore gives a nonzero solution.

Define $\Psi(f)=\sum_{i=1}^r v_i\tau_i(f)$. This map is linear over $K$ since each $\tau_i$ fixes $K$. Let $f$ be a function in (iii). At each position $j$ with $f(P_j)=y_j$, we have $(\tau_i(f))(P_j)=\tau_i(y_j)$ if $\tau_i$ fixes $P_j$, and $v_i(P_j)=0$ otherwise. Hence $\Psi(f)(P_j)=\sum_{i=1}^r v_i(P_j)\tau_i(y_j)=0$. Since each $\tau_i$ fixes $P_\infty$, we have $\Psi(f)\in\cL_{q^m}((s+h)P_\infty)$. By $r\geq4/\eta$,
\[
    s+h\leq s+\g+3\eta n/8<s+\g+1+\eta n.
\]
Thus $\Psi(f)$ has more than $s+h$ distinct zeros, so $\Psi(f)=0$.

Since $(v_1,\ldots,v_r)\neq\mathbf{0}$ and $(\tau_i(u_j))_{i,j\in[r]}$ is nonsingular, $\Psi(u_j)\neq0$ for some $j$. We replace $V$ by $V\cap\ker\Psi$ and recompute $A$ as the $K$-span of the new $V$. This keeps every function in (iii) and strictly decreases $\dim_K A$, since
\[
    \spa_K(V\cap\ker\Psi)\subseteq A\cap\ker\Psi\subsetneq A.
\]
After at most $m$ iterations, $\dim_K A\leq r-1$.

To compute a basis of $V\cap\ker\Psi$, apply $\Psi$ to each element of an $\F_q$-basis of $V$. Write each image in a basis of $\cL_{q^m}((s+h)P_\infty)$ over $\F_{q^m}$ and expand the coefficients in $e_1,\ldots,e_m$. Gaussian elimination over $\F_q$ now gives a basis of $V\cap\ker\Psi$. Using the coordinates in \eqref{eq:constant-basis}, select a maximal subset of this basis that is linearly independent over $K$. These functions form a basis of the new $A$ and belong to $\cL_{q^m}(sP_\infty)$. Since $m$ and $r$ are independent of $n$ and $s+h=O(n)$, the linear systems have $O(n)$ equations and unknowns. By condition~\ref{cond:complexity}, the entire procedure takes deterministic time polynomial in $n$.
\end{proof}

To bound the list size, we adapt the Galois determinant argument of Alrabiah et al.~\cite[Proposition~4.3]{AGG26}. For a fixed list of message functions, we need only one nonzero minor for each affinely independent subset of the list.

\begin{thm}\label{thm:list-size}
Suppose that $D\geq\max_{1\leq j\leq r-1}(2j/\eta)\binom{\floor{(2/\eta)^j}+1}{j+1}$. Then, for every $\mathbf{y}\in\F_{q^m}^n$, there are at most $\ceil{2/\eta}$ functions $f\in\cL_{q^m}(sP_\infty)$ satisfying $|\{i\in[n]:f(P_i)=y_i\}|\geq s+\g+1+\eta n$. Moreover, there are at most $\floor{2(1-R)/\varepsilon}$ codewords of $\cC$ within Hamming distance $(1-R-\varepsilon)n$ of $\mathbf{y}$.
\end{thm}

\begin{proof}
Fix $\mathbf{y}\in\F_{q^m}^n$ and an integer $1\leq L<r$. Let $S\subseteq\cL_{q^m}(sP_\infty)$ consist of $L+1$ distinct functions, and let $S_i=\{f\in S:f(P_i)=y_i\}$ for each $i\in[n]$. We first show that
\[
    \sum_{i=1}^n|S_i|\leq n+L\left(s+\frac{3\eta n}{8}\right).
\]
For each subset $\{f_0,\ldots,f_t\}\subseteq S$ with $1\leq t\leq L$ whose differences $f_1-f_0,\ldots,f_t-f_0$ are linearly independent over $\F_q(\mathcal{X})$, fix an ordering of its elements. Using \eqref{eq:constant-basis}, write $f_j-f_0=\sum_{\ell=1}^m b_{\ell j}e_\ell$ with $b_{\ell j}\in\cL_q(sP_\infty)$. The coefficient matrix $(b_{\ell j})_{\ell\in[m],j\in[t]}$ has rank $t$, so choose one $t\times t$ submatrix with nonzero determinant. This determinant belongs to $\cL_q(tsP_\infty)$. By condition~\ref{cond:degree}, at most $ts/D$ evaluation points are zeros of this determinant. We use the fixed orderings of these subsets whenever we choose independent differences below.

Let $E\subseteq[n]$ consist of all positions where at least one of the chosen determinants vanishes. Since $\eta<1/2$, we have $\floor{(2/\eta)^L}+1\geq2(L+1)$. Hence, the bound on $D$ gives $D\geq(2L/\eta)\binom{2(L+1)}{L+1}\geq(2L/\eta)2^{L+1}$. There are at most $\binom{L+1}{t+1}$ chosen determinants of order $t$, and thus
\[
    |E|\leq\frac{s}{D}\sum_{t=1}^L t\binom{L+1}{t+1}=\frac{((L-1)2^L+1)s}{D}\leq\frac{\eta s}{4}.
\]
For each nonempty $T\subseteq S$, take any $f_0\in T$ and define $d(T)=\dim_{\F_q(\mathcal{X})}\spa_{\F_q(\mathcal{X})}\{f-f_0:f\in T\}$. This is the affine dimension of $T$ and does not depend on the choice of $f_0$. Set $d(\varnothing)=0$ and $B=s+\eta n/8$. We show that $\sum_{i\notin E}d(T\cap S_i)\leq Bd(T)$ for every $T\subseteq S$.

If $d(T)=0$, the bound holds since $|T|\leq1$. Otherwise, let $d=d(T)$ and choose $f_0,\ldots,f_d\in T$ such that $u_j=f_j-f_0$, $j\in[d]$, are linearly independent over $\F_q(\mathcal{X})$. By Lemma~\ref{lem:galois}, there are automorphisms $\tau_1,\ldots,\tau_d$ such that $M=(\tau_j(u_\ell))_{j,\ell\in[d]}$ is nonsingular. Since $d\leq L<r$, each $\tau_j$ moves at most $\ceil{n/a}\log_2d\leq\eta n/8$ evaluation points. Every entry of $M$ belongs to $\cL_{q^m}(sP_\infty)$, so $0\neq\det M\in\cL_{q^m}(dsP_\infty)$.

Fix $i\notin E$ and let $d_i=d(T\cap S_i)$ and $b_i=|\{j\in[d]:\tau_j(P_i)\neq P_i\}|$. We claim that $d_i\leq\ord_{P_i}(\det M)+b_i$, where $\ord_{P_i}(\det M)$ is the order of vanishing at $P_i$, equal to zero if $\det M(P_i)\neq0$. This holds if $d_i\leq b_i$. Suppose that $d_i>b_i$ and choose $d_i+1$ functions in $T\cap S_i$ with linearly independent differences $v_1,\ldots,v_{d_i}$. Write $(v_1,\ldots,v_{d_i})=(u_1,\ldots,u_d)C$ for a $d\times d_i$ matrix $C$ over $\F_q(\mathcal{X})$. Let $U$ and $V$ be the matrices of coefficients of the $u_j$ and $v_j$, respectively, in the basis $e_1,\ldots,e_m$. Then $V=UC$. Since $i\notin E$, the chosen minors of $U$ and $V$ are nonzero at $P_i$. By Cramer's rule, the chosen minor of $U$ gives expressions for the entries of $C$ with denominators nonzero at $P_i$. Since $V(P_i)=U(P_i)C(P_i)$ and $V(P_i)$ has rank $d_i$, the matrix $C(P_i)$ also has rank $d_i$.

All the chosen functions agree with $y_i$ at $P_i$, so $v_\ell(P_i)=0$ for every $\ell\in[d_i]$. For each $j\in[d]$ with $\tau_j(P_i)=P_i$, we have $(\tau_j(v_\ell))(P_i)=\tau_j(v_\ell(P_i))=0$ for every $\ell\in[d_i]$. Applying $\tau_j$ to $(v_1,\ldots,v_{d_i})=(u_1,\ldots,u_d)C$ and evaluating at $P_i$ shows that row $j$ of $M(P_i)C(P_i)$ is zero, since $\tau_j$ fixes the entries of $C$. As $C(P_i)$ has rank $d_i$, these rows of $M(P_i)$ span a space of dimension at most $d-d_i$. Adding the other $b_i$ rows gives $\rank M(P_i)\leq d-d_i+b_i$.

Since all entries of $M$ are regular at $P_i$, we can apply \cite[Lemma~2.13]{GRSZ26} over $\F_{q^m}(\mathcal{X})$ at $P_i$ to obtain
\[
   \ord_{P_i}(\det M)\geq d-\rank M(P_i)\geq d_i-b_i.
\]

Since $0\neq\det M\in\cL_{q^m}(dsP_\infty)$, we have $\sum_{i=1}^n\ord_{P_i}(\det M)\leq ds$. Each $\tau_j$ moves at most $\eta n/8$ evaluation points, so $\sum_{i\notin E}b_i\leq d\eta n/8$. Summing the bound on $d_i$ gives
\[
    \sum_{i\notin E}d(T\cap S_i)\leq ds+d\eta n/8=Bd(T).
\]
We now use the counting argument from the proof of \cite[Theorem~3.2]{YZ26RS} to bound the number of agreements outside $E$. Write $(x)_+=\max\{x,0\}$ and let
\[
    A(T)=\sum_{i\notin E}(|T\cap S_i|-1)_+,\qquad
    w=\max_{T\subseteq S,\,|T|\geq2}\frac{A(T)}{|T|-1}.
\]
Choose $T$ attaining the maximum and let $d=d(T)$. Since $|T|\geq2$, we have $d\geq1$.

To apply the partition lemma of Chen and Zhang~\cite[Lemma~2.18]{CZ25} over a finite field, fix $i_0\notin E$, which exists since $|E|\leq\eta s/4<n$. For each $f\in T$, write $f=\sum_{j=1}^m c_je_j$ as in \eqref{eq:constant-basis} and associate with $f$ the vector $(c_1(P_{i_0}),\ldots,c_m(P_{i_0}))\in\kappa(Q_{i_0})^m$. This preserves the affine dimension of every subset of $T$. Indeed, each chosen minor remains nonzero at $P_{i_0}$, and every minor that vanishes identically remains zero. Subtract one of these vectors from all the vectors and apply the lemma. We obtain a partition of $T$ into $d+1$ nonempty sets $H_0,\ldots,H_d$ such that any choice of one function from each set is affinely independent over $\F_q(\mathcal{X})$.

For each $i\notin E$, let $h_i$ be the number of sets $H_j$ meeting $T\cap S_i$. Choosing one function from each nonempty $H_j\cap S_i$ gives $h_i$ affinely independent functions, since we can extend this choice to all $d+1$ sets. Thus $(h_i-1)_+\leq d(T\cap S_i)$. Counting the functions in $T\cap S_i$ by parts gives
\[
    (|T\cap S_i|-1)_+=(h_i-1)_++\sum_{j=0}^d(|H_j\cap S_i|-1)_+.
\]
We have $A(H_j)\leq (|H_j|-1)w$ by the definition of $w$ when $|H_j|\geq 2$, and $A(H_j)=0$ when $|H_j|=1$. Summing the identity over $i\notin E$ gives
\[
    (|T|-1)w=A(T)
    \leq \sum_{i\notin E}d(T\cap S_i)+\sum_{j=0}^d A(H_j)
    \leq Bd+(|T|-d-1)w.
\]
Since $d>0$, we obtain $w\leq B$ and hence $A(S)\leq LB$. For $i\in E$, we have $|S_i|\leq L+1$. Therefore,
\[
    \sum_{i=1}^n|S_i|\leq n+A(S)+L|E|\leq n+L\left(s+\frac{3\eta n}{8}\right).
\]

For the first assertion, let $L=\ceil{2/\eta}<r$. Suppose that $S$ consists of $L+1$ distinct functions in $\cL_{q^m}(sP_\infty)$, each with at least $s+\g+1+\eta n$ agreements with $\mathbf{y}$. The bound on $\sum_{i=1}^n|S_i|$ gives $(L+1)(s+\eta n)\leq n+L(s+3\eta n/8)$, or $s+(1+5L/8)\eta n\leq n$. This contradicts $5L\eta/8\geq5/4$.

For the second assertion, we may assume $1-R\geq\varepsilon$, since otherwise the decoding radius is negative. Let $L=\floor{(1-R)/\eta}$, so $2\leq L<r$. Suppose there are $L+1$ distinct codewords within Hamming distance $(1-R-\varepsilon)n$ of $\mathbf{y}$. Let $S$ consist of their message functions. Each has at least $k+2\eta n$ agreements with $\mathbf{y}$. Since $s\leq k+\g-1\leq k+\eta n/2$, we obtain
\[
    (L+1)(k+2\eta n)\leq\sum_{i=1}^n|S_i|\leq n+L\left(k+\frac{7\eta n}{8}\right).
\]
Hence, $(2+9L/8)\eta\leq1-R$. However, $L\geq(1-R)/\eta-1$ gives $(2+9L/8)\eta\geq9(1-R)/8+7\eta/8>1-R$, a contradiction. Since $\eta=\varepsilon/2$, the list size is at most $\floor{2(1-R)/\varepsilon}$.
\end{proof}

\section{List Decoding Algorithm}\label{sec:list-decoding}
Given a received word $\mathbf{y}=(y_1,\ldots,y_n)\in\F_{q^m}^n$, we use Theorem~\ref{thm:linear-space} to compute an $\F_q(\mathcal{X})$-linear space $A\subseteq\F_{q^m}(\mathcal{X})$ of dimension $d\leq r-1$ with a basis $u_1,\ldots,u_d\in\cL_{q^m}(sP_\infty)$. This space contains every $f\in\cL_{q^m}(sP_\infty)$ satisfying $|\{i\in[n]:f(P_i)=y_i\}|\geq s+\g+1+\eta n$. We will find all $f\in A\cap\cL_{q^m}(sP_\infty)$ satisfying the weaker condition $|\{i\in[n]:f(P_i)=y_i\}|\geq s+1+\eta n$. We then keep only those whose codewords have Hamming distance at most $(1-R-\varepsilon)n$ from $\mathbf{y}$. If $d=0$, we only need to check the zero function. We now assume that $d\geq 1$.

Using \eqref{eq:constant-basis}, we write $u_j=\sum_{\ell=1}^m a_{\ell j}e_\ell$ for each $j\in[d]$ and $f=\sum_{\ell=1}^m f_\ell e_\ell$ for any $f\in A\cap\cL_{q^m}(sP_\infty)$, where $a_{\ell j},f_\ell\in\cL_q(sP_\infty)$. Since $u_1,\ldots,u_d$ form a basis of $A$ over $\F_q(\mathcal{X})$, we can also write $f=\sum_{j=1}^d c_ju_j$ for some $c_1,\ldots,c_d\in\F_q(\mathcal{X})$. Comparing the coefficients of $e_1,\ldots,e_m$, we obtain
\[
    \begin{pmatrix} f_1\\ \vdots\\ f_m \end{pmatrix}
    =
    \begin{pmatrix} a_{11}&\cdots&a_{1d}\\ \vdots&\ddots&\vdots\\ a_{m1}&\cdots&a_{md} \end{pmatrix}
    \begin{pmatrix} c_1\\ \vdots\\ c_d \end{pmatrix}.
\]
Since $u_1,\ldots,u_d$ are linearly independent over $\F_q(\mathcal{X})$, the $m\times d$ matrix $(a_{\ell j})_{\ell\in[m],j\in[d]}$ has rank $d$ over $\F_q(\mathcal{X})$. Choose distinct row indices $i_1,\ldots,i_d\in[m]$ such that the matrix $U=(a_{i_\ell j})_{\ell,j\in[d]}$ is nonsingular.

For each $\ell\in[d]$, let $z_\ell=f_{i_\ell}$, and write $\mathbf{z}=(z_1,\ldots,z_d)^T$. Then $\mathbf{z}=U(c_1,\ldots,c_d)^T$, so
\begin{equation}\label{eq:message-recovery}
    f=(u_1,\ldots,u_d)U^{-1}\mathbf{z}.
\end{equation}
Each $z_j$ belongs to $\cL_q(sP_\infty)$, and \eqref{eq:message-recovery} uniquely determines $f$ from $\mathbf{z}$. Our goal is to find all $z_1,\ldots,z_d\in\cL_q(sP_\infty)$ for which this function $f$ belongs to $\cL_{q^m}(sP_\infty)$ and satisfies $|\{i\in[n]:f(P_i)=y_i\}|\geq s+1+\eta n$.

Since all entries of $U$ belong to $\cL_q(sP_\infty)$, we have $0\neq\det U\in\cL_q(dsP_\infty)$. By condition~\ref{cond:degree}, there are at most $ds/D$ indices $i\in[n]$ such that $\det U(P_i)=0$.

For each $i\in[n]$ with $\det U(P_i)\neq 0$, define $(v_{i1},\ldots,v_{id})=(u_1(P_i),\ldots,u_d(P_i))U(P_i)^{-1}$. Each $v_{ij}$ belongs to $\F_{q^m}$. Here $U(P_i)$ is obtained by evaluating every entry of $U$ at $P_i$. By \eqref{eq:message-recovery}, we have $f(P_i)=y_i$ if and only if $\sum_{j=1}^d v_{ij}z_j(P_i)=y_i$.

Let $\mathbf{Z}=(Z_1,\ldots,Z_d)^T$ be a vector of formal variables. Following \cite[Definition~6.14]{AGG26}, we expand the coefficients of $\sum_{j=1}^d v_{ij}Z_j-y_i$ in a basis of $\F_{q^m}$ over $\kappa(Q_i)$. Denote the resulting affine linear forms over $\kappa(Q_i)$ by $L_{i1},\ldots,L_{i,m/\deg Q_i}$, and let $\Lambda_i$ be their span over $\kappa(Q_i)$. Write $\mathbf{z}(P_i)=(z_1(P_i),\ldots,z_d(P_i))^T$. Since each $z_j$ belongs to $\cL_q(sP_\infty)$, its value $z_j(P_i)$ lies in $\kappa(Q_i)$. Thus, comparing coefficients in the chosen basis gives
\[
    f(P_i)=y_i \quad\Longleftrightarrow\quad
    L(\mathbf{z}(P_i))=0\ \text{for every } L\in\Lambda_i.
\]

Choose a positive integer $T$ such that $(1-\eta/16)^{-T}>\binom{d+T}{d}$. Such a $T$ exists because the left side grows exponentially in $T$, whereas the right side is a polynomial of degree $d$. Thus, $T$ depends only on $d$ and $\eta$. List all monomials in $Z_1,\ldots,Z_d$ of total degree at most $T$ as $N_1,\ldots,N_v$, where $v=\binom{d+T}{d}$. Order them by increasing total degree, breaking ties by the order $\prec$ on exponent vectors from Section~\ref{sec:prelims}. In particular, $N_1=1$. We use this order throughout the algorithm.

For $\mathbf{z}\in\cL_q(sP_\infty)^d$, define the row vector $\mathbf{m}(\mathbf{z})=(N_1(\mathbf{z}),\ldots,N_v(\mathbf{z}))$. Here $N_j(\mathbf{z})$ is obtained by substituting $z_1,\ldots,z_d$ for $Z_1,\ldots,Z_d$ in $N_j$. Each entry belongs to $\cL_q(TsP_\infty)$, and the first entry is $1$. Thus, $\mathbf{m}(\mathbf{z})\in\cL_q(TsP_\infty)^v$. We use the same definition when the entries of $\mathbf{z}$ belong to another field.

For a polynomial $H(\mathbf{Z})=\sum_{j=1}^v h_jN_j(\mathbf{Z})$ of total degree at most $T$, define its coefficient column by $[H]=(h_1,\ldots,h_v)^T$. Its $j$-th entry is the coefficient of $N_j$, with a zero whenever $N_j$ does not appear in $H$. Thus, $[H]$ always has $v$ entries, even if $H$ has degree less than $T$. If the coefficients of $H$ and the entries of $\mathbf{z}$ belong to a common field, then
\begin{equation}\label{eq:monomial-evaluation}
    \mathbf{m}(\mathbf{z})[H]=H(\mathbf{z}).
\end{equation}
We also index the columns of every matrix with $v$ columns by $N_1,\ldots,N_v$. Any subset of these monomials or columns retains its original order.

We start with the $\F_q$-linear space $W=\cL_q(TsP_\infty)^v$, which contains $\mathbf{m}(\mathbf{z})$ for every $\mathbf{z}\in\cL_q(sP_\infty)^d$. Each step either finishes processing $W$ or replaces it by one or two subspaces. We will show that, for every function $f$ we seek, its vector $\mathbf{m}(\mathbf{z})$ remains in at least one of the spaces being processed until $f$ is recovered. The space $W$ can also contain vectors that are not of the form $\mathbf{m}(\mathbf{z})$.

We represent each space $W$ by a basis over $\F_q$. A basis of the initial space $\cL_q(TsP_\infty)^v$ can be obtained by placing each basis function of $\cL_q(TsP_\infty)$ in each of the $v$ positions separately, with all other entries equal to zero. Since $P_\infty$ is a rational point, we have $\dim_{\F_q}W\leq v(Ts+1)=O(n)$.

Choose a positive integer $C$ such that $C\geq\binom{u+2\cdot6^u+2}{u}$ for every integer $1\leq u\leq2(d+1+v)$. The integer $C$ depends only on $d$ and $\eta$ and will bound the number of rows in the linear system in Lemma~\ref{lem:local-product}.

Choose one closed point $Q^*$ of $\mathcal{X}$ with $\deg Q^*>\max\{vTs,2D,CTs,\g+\floor{D\eta n/2}\}$, and use it throughout the algorithm. The construction in the proof of Lemma~\ref{lem:auxiliary-point} uses the computations in condition~\ref{cond:complexity} to find this point deterministically in time polynomial in $n$, with $\deg Q^*$ polynomial in $n$. Since $\deg Q^*>2D$, the point $Q^*$ is distinct from $P_\infty,Q_1,\ldots,Q_n$. Its residue field $\kappa(Q^*)$ need not be a subfield of $\F_{q^m}$.

For $\mathbf{w}=(w_1,\ldots,w_v)$, write $\mathbf{w}(Q^*)=(w_1(Q^*),\ldots,w_v(Q^*))$. If $\mathbf{w}\in\cL_q(TsP_\infty)^v$, this row belongs to $\kappa(Q^*)^v$. For a subspace $W\subseteq\cL_q(TsP_\infty)^v$, write $W(Q^*)=\{\mathbf{w}(Q^*):\mathbf{w}\in W\}$. Evaluation commutes with addition and multiplication, so $\mathbf{m}(\mathbf{z})(Q^*)=\mathbf{m}(\mathbf{z}(Q^*))$ and $\mathbf{m}(\mathbf{z})(P_i)=\mathbf{m}(\mathbf{z}(P_i))$.

The following lemma shows that the rank of a matrix over $\F_q(\mathcal{X})$ remains unchanged after evaluating its entries at a closed point of sufficiently large degree.

\begin{lemma}\label{lem:rank-preservation}
Let $h\geq 0$ be an integer and let $M$ be a matrix with entries in $\cL_q(hP_\infty)$ and rank $b$ over $\F_q(\mathcal{X})$. If $Q\neq P_\infty$ is a closed point with $\deg Q>bh$, then $\operatorname{rank}_{\kappa(Q)}M(Q)=b$.
\end{lemma}

\begin{proof}
All minors of order greater than $b$ are zero functions, so $M(Q)$ has rank at most $b$. If $b\geq1$, choose a nonzero minor of order $b$. It belongs to $\cL_q(bhP_\infty)$ and cannot vanish at $Q$ since $\deg Q>bh$. Thus, $M(Q)$ has rank $b$.
\end{proof}

For the current space $W$, take a basis $\mathbf{w}_1,\ldots,\mathbf{w}_{\dim_{\F_q}W}$ over $\F_q$ and evaluate these vectors at $Q^*$. Gaussian elimination over $\kappa(Q^*)$ selects a maximal set of independent original rows. Reorder the basis so that the selected rows are $\mathbf{w}_1(Q^*),\ldots,\mathbf{w}_b(Q^*)$, and form the function matrix
\[
    M=\begin{pmatrix} \mathbf{w}_1\\ \vdots\\ \mathbf{w}_b \end{pmatrix}\in\cL_q(TsP_\infty)^{b\times v}.
\]
Thus, $b=\dim_{\kappa(Q^*)}\spa_{\kappa(Q^*)}W(Q^*)\leq v$. Both $M$ and the matrix formed by the full basis of $W$ have $v$ columns and entries in $\cL_q(TsP_\infty)$. Since $\deg Q^*>vTs$, Lemma~\ref{lem:rank-preservation} shows that both have rank $b$ over $\F_q(\mathcal{X})$. Therefore, the rows of $M$ form a basis of $\spa_{\F_q(\mathcal{X})}W$. We keep the full $\F_q$-basis of $W$ for computing its subspaces. In general, $b$ can be smaller than $\dim_{\F_q}W$.

If $b=0$ or the first column of $M(Q^*)$ is zero, then $W$ cannot contain any vector of the form $\mathbf{m}(\mathbf{z})$, since the first entry of $\mathbf{m}(\mathbf{z})$ is always $1$. In either case, we discard $W$. In what follows, we assume that the first column of $M(Q^*)$ is nonzero.

Consider the columns of $M(Q^*)$ in the order $N_1,\ldots,N_v$. Select a column if it is not a linear combination of the previously selected columns over $\kappa(Q^*)$. For $0\leq j\leq T$, let $\mathcal{P}_j$ consist of the selected monomials of degree at most $j$, and let $b_j=|\mathcal{P}_j|$. Since the first column is nonzero, $\mathcal{P}_0=\{1\}$, and hence $\mathcal{P}_0\subseteq\cdots\subseteq\mathcal{P}_T$ and $1=b_0\leq\cdots\leq b_T=b$.

For each $j$, the columns corresponding to $\mathcal{P}_j$ are independent and span all columns indexed by monomials of degree at most $j$ in $M(Q^*)$. By Lemma~\ref{lem:rank-preservation}, the columns indexed by $\mathcal{P}_j$ are also independent in $M$ and span its columns of degree at most $j$ over $\F_q(\mathcal{X})$. The matrix $M$ retains all $v$ columns.

\begin{lemma}\label{lem:choice-t}
There exists an integer $t\in[T]$ such that $b_t-b_{t-1}\leq\eta b_t/16$.
\end{lemma}

\begin{proof}
Otherwise, we have $b_j>(1-\eta/16)^{-1}b_{j-1}$ for every $j\in[T]$. Since $b_0=1$, it follows that $b_T>(1-\eta/16)^{-T}>\binom{d+T}{d}=v$, contradicting $b_T=b\leq v$.
\end{proof}

For each current space $W$, choose an integer $t$ as in Lemma~\ref{lem:choice-t}. The value of $t$ may change when $W$ changes, while $T$ remains fixed throughout the algorithm.

Over the algebraic closure $\overline{\kappa(Q^*)}$ of $\kappa(Q^*)$, we seek nonzero polynomials $\ell(\mathbf{Z})=\sum_{N\in\mathcal{P}_1}a_NN(\mathbf{Z})$ and $G(\mathbf{Z})=\sum_{N'\in\mathcal{P}_{t-1}}b_{N'}N'(\mathbf{Z})$. Their product has total degree at most $t\leq T$. In the fixed order $N_1,\ldots,N_v$, the $j$-th entry of $[\ell G]$ is
\[
    ([\ell G])_j=\sum_{\substack{N\in\mathcal{P}_1,\ N'\in\mathcal{P}_{t-1}\\NN'=N_j}}a_Nb_{N'}\qquad(j\in[v]).
\]
All pairs with product $N_j$ contribute to this sum. If there is no such pair, the entry is zero. The columns $[\ell]$ and $[G]$ also have $v$ entries in the order $N_1,\ldots,N_v$, with zeros in the unused positions.

We ask whether these nonzero polynomials can be chosen so that $M(Q^*)[\ell G]=\mathbf{0}$.
For $k\in[b]$ and $N=N_j$, let $M_{k,N}$ denote the entry of $M$ in row $k$ and column $j$. In particular, $M_{k,NN'}$ is the entry in the column indexed by the product monomial $NN'$. Expanding $M(Q^*)[\ell G]=\mathbf{0}$ gives $b$ quadratic equations in $a_N$ and $b_{N'}$. To require that both polynomials are nonzero, introduce additional unknowns $a'_N$ and $b'_{N'}$ and consider
\begin{equation}\label{eq:product-system}
    \begin{cases}
        \displaystyle\sum_{N\in\mathcal{P}_1}
        \sum_{N'\in\mathcal{P}_{t-1}}
        M_{k,NN'}(Q^*)a_Nb_{N'}=0,
        & k\in[b],\\[2mm]
        \displaystyle\sum_{N\in\mathcal{P}_1}a_Na'_N=1,\\[2mm]
        \displaystyle\sum_{N'\in\mathcal{P}_{t-1}}b_{N'}b'_{N'}=1.
    \end{cases}
\end{equation}
The last two equations can be satisfied exactly when some $a_N$ and some $b_{N'}$ are nonzero. Thus, \eqref{eq:product-system} has a solution over $\overline{\kappa(Q^*)}$ if and only if there exist nonzero $\ell,G$ with these monomials satisfying $M(Q^*)[\ell G]=\mathbf{0}$.

The system has $b+2\leq v+2$ equations and $2(b_1+b_{t-1})\leq 2(d+1+v)$ unknowns, and each equation has total degree at most two. In particular, the numbers of equations and unknowns are independent of $n$. Theorem~\ref{thm:find-product} in Section~\ref{sec:polynomial-time} shows how to solve this system deterministically in time polynomial in $n$.

Suppose first that the system \eqref{eq:product-system} has a solution over $\overline{\kappa(Q^*)}$. Let $\ell$ and $G$ be the two nonzero polynomials obtained from this solution, and let $F'$ be a finite extension of $\kappa(Q^*)$ containing their coefficients. We define two subspaces of $W$ over $\F_q$ by
\[
    W_1=\{\mathbf{w}\in W:\mathbf{w}(Q^*)[\ell]=0\},
    \qquad
    W_2=\{\mathbf{w}\in W:\mathbf{w}(Q^*)[G]=0\}.
\]
The equations defining $W_1$ and $W_2$ are evaluated in $F'$. Recall that the rows of $M(Q^*)$ form a basis of $\spa_{\kappa(Q^*)}W(Q^*)$, which has dimension $b$.

\begin{lemma}\label{lem:product-branch}
If $\mathbf{z}\in\cL_q(sP_\infty)^d$ and $\mathbf{m}(\mathbf{z})\in W$, then $\mathbf{m}(\mathbf{z})\in W_1\cup W_2$. Moreover, $\dim_{\kappa(Q^*)}\spa_{\kappa(Q^*)}W_i(Q^*)\leq b-1$ for $i\in[2]$.
\end{lemma}

\begin{proof}
Since $\mathbf{m}(\mathbf{z})\in W$, its value at $Q^*$ belongs to the row space of $M(Q^*)$. Thus, $M(Q^*)[\ell G]=\mathbf{0}$ and \eqref{eq:monomial-evaluation} give $\ell(\mathbf{z}(Q^*))G(\mathbf{z}(Q^*))=0$. At least one factor vanishes, so $\mathbf{m}(\mathbf{z})\in W_1\cup W_2$.

The columns of $M(Q^*)$ indexed by $\mathcal{P}_1$ are linearly independent over $\kappa(Q^*)$ and remain so over $F'$. Since $\ell$ is nonzero and uses only monomials in $\mathcal{P}_1$, we have $M(Q^*)[\ell]\neq\mathbf{0}$. Hence, $\mathbf{w}\mapsto\mathbf{w}[\ell]$ is a nonzero $\kappa(Q^*)$-linear map from the row space of $M(Q^*)$ to $F'$. Its kernel contains $\spa_{\kappa(Q^*)}W_1(Q^*)$ and has dimension at most $b-1$. The same argument with $G$ and $\mathcal{P}_{t-1}$ gives the bound for $W_2$.
\end{proof}

To compute a basis of $W_1$, write $\mathbf{w}$ in the $\F_q$-basis of $W$ and substitute into $\mathbf{w}(Q^*)[\ell]=0$. Comparing coefficients in a basis of $F'$ over $\F_q$ gives homogeneous linear equations over $\F_q$. We solve these equations by Gaussian elimination. Replacing $\ell$ by $G$ gives a basis of $W_2$ in the same way.

We process both $W_1$ and $W_2$. By Lemma~\ref{lem:product-branch}, every $\mathbf{m}(\mathbf{z})\in W$ is retained in at least one of them. They may both contain $\mathbf{m}(\mathbf{z})$, so we remove repeated codewords at the end.

Suppose now that \eqref{eq:product-system} has no solution over $\overline{\kappa(Q^*)}$. We will find a nonzero function $J$ such that, whenever $J(P_i)\neq 0$, the system with $M(P_i)$ in place of $M(Q^*)$ also has no solution over $\overline{\kappa(Q_i)}$.

\begin{lemma}\label{lem:local-product}
Suppose that \eqref{eq:product-system} has no solution over $\overline{\kappa(Q^*)}$. We can find a nonzero $J\in\cL_q(CTsP_\infty)$ such that, whenever $J(P_i)\neq 0$, we have $M(P_i)[\ell G]\neq\mathbf{0}$ for any nonzero polynomials $\ell,G$ over $\overline{\kappa(Q_i)}$ using only monomials in $\mathcal{P}_1,\mathcal{P}_{t-1}$, respectively.
\end{lemma}

\begin{proof}
We follow the proof of \cite[Theorem~6.18]{AGG26} to obtain a linear system over $\F_q(\mathcal{X})$. Replace $M(Q^*)$ in \eqref{eq:product-system} by $M$ and move the two constants $1$ to the left. Denote the resulting polynomials in $u=2(b_1+b_{t-1})$ variables by $F_1,\ldots,F_{b+2}$. Comparing coefficients in $\sum_{k=1}^{b+2} H_k F_k=1$ with $\deg H_k\leq2\cdot6^u$ gives a linear system $B\mathbf{x}=\mathbf{c}$ in the coefficients of the $H_k$. Here $\mathbf{c}$ is the coefficient column of the constant polynomial $1$. The augmented matrix $(B\mid\mathbf{c})$ has $\binom{u+2\cdot6^u+2}{u}\leq C$ rows, and all its entries belong to $\cL_q(TsP_\infty)$.

Evaluating $B$ at $Q^*$ gives the same system as comparing coefficients after evaluating the $F_k$ at $Q^*$. Since \eqref{eq:product-system} has no solution over $\overline{\kappa(Q^*)}$, Lemma~\ref{lem:polynomial-zero} shows that $B(Q^*)\mathbf{x}=\mathbf{c}$ has a solution. As $\deg Q^*>CTs$, Lemma~\ref{lem:rank-preservation} gives
\[
    \rank B=\rank B(Q^*)=\rank(B(Q^*)\mid\mathbf{c})=\rank(B\mid\mathbf{c}).
\]
By Gaussian elimination, choose a nonsingular submatrix of $B(Q^*)$ of order $\rank B(Q^*)$. Let $J$ be the corresponding minor of $B$. Then $J(Q^*)\neq0$ and $J\in\cL_q(CTsP_\infty)$. For every $i$ with $J(P_i)\neq0$, this minor remains nonzero and evaluation cannot increase the rank of the augmented matrix. Hence,
\[
   \rank B(P_i)\geq\rank B=\rank(B\mid\mathbf{c})
   \geq\rank(B(P_i)\mid\mathbf{c}).
\]
Thus, $B(P_i)\mathbf{x}=\mathbf{c}$ has a solution over $\kappa(Q_i)$. By Lemma~\ref{lem:polynomial-zero}, the system \eqref{eq:product-system} with $M(P_i)$ in place of $M(Q^*)$ has no solution over $\overline{\kappa(Q_i)}$.
\end{proof}

Since $0\neq J\in\cL_q(CTsP_\infty)$, condition~\ref{cond:degree} implies that $J(P_i)=0$ for at most $CTs/D$ indices $i\in[n]$.

Let $M_0$ be the $b\times b$ submatrix of $M$ formed by the columns corresponding to the monomials in $\mathcal{P}_T$. Since $M_0(Q^*)$ is nonsingular and all entries of $M_0$ belong to $\cL_q(TsP_\infty)$, we have $0\neq\det M_0\in\cL_q(bTsP_\infty)$. Thus, there are at most $bTs/D$ indices $i\in[n]$ such that $\det M_0(P_i)=0$.

Let $I=\{i\in[n]:\det U(P_i)\det M_0(P_i)J(P_i)\neq0\}$. We compute $I$ from all $n$ positions for each space $W$. A position excluded for an earlier space may be used again. Require $D\geq8(d+(v+C)T)/\eta$. Since $b\leq v$ and $s<n$, we have
\[
    n-|I|\leq\frac{ds+bTs+CTs}{D}
    \leq\frac{(d+(v+C)T)s}{D}
    \leq\frac{\eta n}{8}.
\]
The lower bound on $D$ depends only on $d$ and $\eta$. When constructing the code, we impose it for every $1\leq d\leq r-1$, together with the bound in Theorem~\ref{thm:list-size}.

For every $i\in I$, the matrix $M(P_i)$ has rank $b$ since $\det M_0(P_i)\neq0$. Adding any $\mathbf{w}\in W$ as a row of $M$ leaves its rank over $\F_q(\mathcal{X})$ equal to $b$. Since this rank cannot increase after evaluation, $\mathbf{w}(P_i)$ belongs to the row space of $M(P_i)$. Similarly, for every $0\leq j\leq T$, the columns indexed by $\mathcal{P}_j$ remain independent since they are columns of $M_0(P_i)$. They span all columns indexed by monomials of degree at most $j$, since these columns have rank at most $b_j$ after evaluation.

Following \cite[Definition~6.14]{AGG26}, we call $i\in I$ a determined position if $M(P_i)[L]=\mathbf{0}$ for every $L\in\Lambda_i$. It suffices to test the forms $L_{i1},\ldots,L_{i,m/\deg Q_i}$ that span $\Lambda_i$. If $\mathbf{m}(\mathbf{z})\in W$, then $\mathbf{m}(\mathbf{z})(P_i)$ belongs to the row space of $M(P_i)$. Thus, at each determined position, \eqref{eq:monomial-evaluation} gives $L(\mathbf{z}(P_i))=0$ for every $L\in\Lambda_i$, so the function $f$ in \eqref{eq:message-recovery} satisfies $f(P_i)=y_i$.

If there are at least $s+1$ determined positions, we solve the equations $f(P_i)=y_i$ at any $s+1$ of them for $f\in\cL_{q^m}(sP_\infty)$. There is at most one solution since the difference of two solutions would vanish at more than $s$ distinct points. If a solution exists and belongs to $A$, we add its codeword to the candidate list. In either case, we finish processing $W$.

We now assume that there are at most $s$ determined positions. We call the remaining positions in $I$ undetermined.

For each undetermined position $i\in I$, choose $L\in\Lambda_i$ with $M(P_i)[L]\neq\mathbf{0}$. Since $L$ has total degree at most one, the columns corresponding to $\mathcal{P}_1$ span $M(P_i)[L]$. Solving a linear system over $\kappa(Q_i)$ therefore gives a polynomial $\ell_i$ over $\kappa(Q_i)$, using only monomials in $\mathcal{P}_1$, such that $M(P_i)[\ell_i]=M(P_i)[L]\neq\mathbf{0}$. In particular, $\ell_i$ is nonzero.

Suppose that $\mathbf{m}(\mathbf{z})\in W$. Its value at $P_i$ belongs to the row space of $M(P_i)$, so $M(P_i)[\ell_i]=M(P_i)[L]$ and \eqref{eq:monomial-evaluation} give $\ell_i(\mathbf{z}(P_i))=L(\mathbf{z}(P_i))$. If $f(P_i)=y_i$, then $L(\mathbf{z}(P_i))=0$, since $L\in\Lambda_i$. Hence, $\ell_i(\mathbf{z}(P_i))=0$.

Set $h=\g+\floor{D\eta n/2}$. We seek a nonzero polynomial $E(\mathbf{Z})=\sum_{N\in\mathcal{P}_t}E_NN(\mathbf{Z})$ with $E_N\in\cL_q(hP_\infty)$. The polynomial $E(P_i,\mathbf{Z})$ is obtained by evaluating each coefficient $E_N$ at $P_i$, leaving the variables unchanged. At each undetermined position $i\in I$, we require a polynomial $G_i$ over $\kappa(Q_i)$, using only monomials in $\mathcal{P}_{t-1}$, such that
\begin{equation}\label{eq:local-interpolation}
    M(P_i)[E(P_i,\mathbf{Z})]=M(P_i)[\ell_iG_i].
\end{equation}
The coefficient columns $[E(P_i,\mathbf{Z})]$ and $[\ell_iG_i]$ each have $v$ entries, so both sides of \eqref{eq:local-interpolation} belong to $\kappa(Q_i)^b$.

If $\mathbf{m}(\mathbf{z})\in W$, then $\mathbf{m}(\mathbf{z})(P_i)$ belongs to the row space of $M(P_i)$. Equations~\eqref{eq:local-interpolation} and~\eqref{eq:monomial-evaluation} therefore give $E(P_i,\mathbf{z}(P_i))=\ell_i(\mathbf{z}(P_i))G_i(\mathbf{z}(P_i))$. Thus, $f(P_i)=y_i$ implies $E(P_i,\mathbf{z}(P_i))=0$. The following lemma counts the linear equations needed to impose \eqref{eq:local-interpolation}.

\begin{lemma}\label{lem:interpolation-constraints}
For each undetermined position $i\in I$, the existence of $G_i$ in \eqref{eq:local-interpolation} is equivalent to $b_t-b_{t-1}$ homogeneous linear equations over $\kappa(Q_i)$ in the values $E_N(P_i)$, $N\in\mathcal{P}_t$.
\end{lemma}

\begin{proof}
We count the equations as in the proof of \cite[Lemma~6.15]{AGG26}. The columns of $M(P_i)$ indexed by $\mathcal{P}_t$ are independent. Thus, the left side of \eqref{eq:local-interpolation} ranges over a space of dimension $b_t$ as the $E_N(P_i)$ vary over $\kappa(Q_i)$. The right side belongs to this space since $\deg(\ell_iG_i)\leq t$. As $\ell_i\neq0$ and $J(P_i)\neq0$, Lemma~\ref{lem:local-product} shows that the map $G_i\mapsto M(P_i)[\ell_iG_i]$ is injective on the span of $\mathcal{P}_{t-1}$. Its image therefore has dimension $b_{t-1}$. Requiring the left side to lie in this image gives $b_t-b_{t-1}$ independent homogeneous linear equations, which we compute by Gaussian elimination.
\end{proof}

We now write each $E_N$ in a basis of $\cL_q(hP_\infty)$ over $\F_q$. After substitution, each equation in Lemma~\ref{lem:interpolation-constraints} gives at most $\deg Q_i\leq2D$ equations over $\F_q$ by comparing coefficients in a basis of $\kappa(Q_i)$ over $\F_q$. By Lemma~\ref{lem:choice-t}, the total number of equations is at most
\[
    2Dn(b_t-b_{t-1})\leq D\eta n b_t/8.
\]
By the Riemann-Roch theorem, the number of unknowns is at least $b_t(h+1-\g)>D\eta n b_t/2$. Thus, there are more unknowns than equations, so a nonzero $E$ exists. Since $h=O(n)$ and $b_t\leq v$, the system has $O(n)$ equations and unknowns. Under condition~\ref{cond:complexity}, we can find such an $E$ by Gaussian elimination in deterministic polynomial time.

The bound $D\geq8(d+(v+C)T)/\eta$ implies $D\geq4(T+1)/\eta$, and our choice of $Q^*$ gives $\deg Q^*>h$. Let $E(Q^*,\mathbf{Z})=\sum_{N\in\mathcal{P}_t}E_N(Q^*)N(\mathbf{Z})$ be obtained by evaluating the coefficients of $E$ at $Q^*$. Define
\begin{equation}\label{eq:interpolation-update}
    W'=\{\mathbf{w}\in W:\mathbf{w}(Q^*)[E(Q^*,\mathbf{Z})]=0\}.
\end{equation}

\begin{lemma}\label{lem:interpolation-update}
We have $\dim_{\kappa(Q^*)}\spa_{\kappa(Q^*)}W'(Q^*)\leq b-1$. If $\mathbf{z}\in\cL_q(sP_\infty)^d$ satisfies $\mathbf{m}(\mathbf{z})\in W$ and the function $f$ in \eqref{eq:message-recovery} belongs to $\cL_{q^m}(sP_\infty)$ with $|\{i\in[n]:f(P_i)=y_i\}|\geq s+1+\eta n$, then $E(\mathbf{z})=0$ and $\mathbf{m}(\mathbf{z})\in W'$.
\end{lemma}

\begin{proof}
At most $s$ positions in $I$ are determined, and at most $\eta n/8$ positions lie outside $I$. Hence, at least $s+1+\eta n-s-\eta n/8=1+7\eta n/8$ undetermined positions in $I$ satisfy $f(P_i)=y_i$. At each of these positions, \eqref{eq:local-interpolation} gives $E(\mathbf{z})(P_i)=E(P_i,\mathbf{z}(P_i))=0$.

Each $z_j$ belongs to $\cL_q(sP_\infty)$, so $N(\mathbf{z})\in\cL_q(tsP_\infty)$ for every $N\in\mathcal{P}_t$. Since $E_N\in\cL_q(hP_\infty)$, it follows that $E(\mathbf{z})\in\cL_q((h+ts)P_\infty)$. By condition~\ref{cond:genus}, $t\leq T$ and the choices of $h$ and $D$, we have
\[
    h+ts\leq\frac{D\eta n}{2}+\g+Ts\leq\frac{D\eta n}{2}+(T+\eta/2)n\leq\frac{3D\eta n}{4}.
\]
Because $E(\mathbf{z})$ belongs to $\F_q(\mathcal{X})$, a zero at $P_i$ makes $Q_i$ a zero of degree at least $D$. If $E(\mathbf{z})$ were nonzero, its zeros at the undetermined positions just counted would give a zero divisor of degree at least $D(1+7\eta n/8)$. Its pole divisor has degree at most $3D\eta n/4$, which is smaller. This is impossible, so $E(\mathbf{z})=0$.

Evaluating $E(\mathbf{z})=0$ at $Q^*$ and using \eqref{eq:monomial-evaluation} gives $\mathbf{m}(\mathbf{z})\in W'$. Since $\deg Q^*>h$, any nonzero coefficient $E_N$ of $E$ remains nonzero at $Q^*$. The columns of $M(Q^*)$ indexed by $\mathcal{P}_t$ are independent, so $M(Q^*)[E(Q^*,\mathbf{Z})]\neq\mathbf{0}$. As in the proof of Lemma~\ref{lem:product-branch}, the equation defining $W'$ therefore gives $\dim_{\kappa(Q^*)}\spa_{\kappa(Q^*)}W'(Q^*)\leq b-1$.
\end{proof}

To compute a basis of $W'$ over $\F_q$, write $\mathbf{w}$ in the full $\F_q$-basis of $W$ and substitute into \eqref{eq:interpolation-update}. Expand the known coefficients in a basis of $\kappa(Q^*)$ over $\F_q$. This gives at most $\deg Q^*$ homogeneous linear equations in $\dim_{\F_q}W$ unknowns. Both numbers are polynomial in $n$, so Gaussian elimination gives a basis of $W'$ in deterministic polynomial time.

This computation uses only the values $E_N(Q^*)$. The new space is a subspace of $W$, so $W'\subseteq\cL_q(TsP_\infty)^v$ and the pole order bound remains $Ts$. Replace $W$ by $W'$ and repeat the procedure.

We can now combine these steps into a list decoding algorithm.

\begin{thm}\label{thm:list-decoding}
Assume conditions~\ref{cond:genus}-\ref{cond:complexity}, with $D$ independent of $n$ and satisfying $D\geq8(d+(v+C)T)/\eta$ for every $1\leq d<r$, where $T,v,C$ are chosen for dimension $d$ as specified in this section. Then, for every $\mathbf{y}\in\F_{q^m}^n$, we can find all codewords of $\cC$ at Hamming distance at most $(1-R-\varepsilon)n$ from $\mathbf{y}$ deterministically in time polynomial in $n$.
\end{thm}

\begin{proof}
By Theorem~\ref{thm:linear-space}, we first compute $A$ and a basis of $d\leq r-1$ functions in $\cL_{q^m}(sP_\infty)$. If $d=0$, we check the zero codeword. Assume that $d\geq1$. Every codeword within distance $(1-R-\varepsilon)n$ comes from a function in $A$ with at least $s+\g+1+\eta n$ equalities $f(P_i)=y_i$. It therefore suffices to find all $f\in A\cap\cL_{q^m}(sP_\infty)$ satisfying $|\{i\in[n]:f(P_i)=y_i\}|\geq s+1+\eta n$ and check the distances of their codewords.

We start Algorithm~\ref{alg:list-decoding} with $W=\cL_q(TsP_\infty)^v$. By Lemmas~\ref{lem:product-branch} and~\ref{lem:interpolation-update}, each time we replace $W$, the value of $b=\dim_{\kappa(Q^*)}\spa_{\kappa(Q^*)}W(Q^*)$ decreases by at least one for each new space. Since $b\leq v$, any sequence of replacements has at most $v$ steps. Each space produces at most two new spaces, so the algorithm processes at most $2^{v+1}-1$ spaces.

Fix such a function $f$ and let $\mathbf{z}$ be its vector in \eqref{eq:message-recovery}. Initially, $\mathbf{m}(\mathbf{z})\in W$. By the same two lemmas, whenever we replace a space containing $\mathbf{m}(\mathbf{z})$, at least one of the new spaces also contains it. Since the first entry of $\mathbf{m}(\mathbf{z})$ is $1$, the algorithm cannot discard a space containing this vector. Thus, we eventually reach a space with at least $s+1$ determined positions. The function $f$ satisfies $f(P_i)=y_i$ at all these positions, so the algorithm recovers $f$ uniquely. After removing repeated codewords and checking the Hamming distances, we obtain exactly the required list.

For fixed $\varepsilon$, the number of spaces is bounded by a constant independent of $n$, and each space has dimension $O(n)$ over $\F_q$. Under condition~\ref{cond:complexity}, the construction in the proof of Lemma~\ref{lem:auxiliary-point} gives $Q^*$ and the required evaluations in deterministic polynomial time. By Theorem~\ref{thm:find-product}, we can solve \eqref{eq:product-system} in deterministic polynomial time. All remaining steps use function field operations and linear systems of polynomial size, so the entire algorithm takes deterministic time polynomial in $n$.
\end{proof}

The complete procedure is summarized below. Each space in the list of spaces is stored by a basis over $\F_q$.

\begin{algorithm}[H]
\caption{List Decoding of One-Point AG Codes}
\label{alg:list-decoding}
\begin{algorithmic}[1]
\Require A received word $\mathbf{y}\in\F_{q^m}^n$.
\Ensure All codewords of $\cC$ at Hamming distance at most $(1-R-\varepsilon)n$ from $\mathbf{y}$.
\State Compute $A$ and its basis $u_1,\ldots,u_d$ by Theorem~\ref{thm:linear-space}.
\If{$d=0$}
    \State Return $\{\mathbf{0}\}$ if its Hamming distance from $\mathbf{y}$ is at most $(1-R-\varepsilon)n$. Otherwise, return $\varnothing$.
\EndIf
\State Compute $U$, then $\Lambda_i$ for each $i\in[n]$ with $\det U(P_i)\neq 0$.
\State Use the fixed values of $T,v,C$ for dimension $d$, and set $h=\g+\floor{D\eta n/2}$.
\State Construct $Q^*$ with $\deg Q^*>\max\{vTs,2D,CTs,h\}$ as in the proof of Lemma~\ref{lem:auxiliary-point}.
\State Start an empty candidate list and a list of spaces containing $\cL_q(TsP_\infty)^v$.
\While{the list of spaces is nonempty}
    \State Remove a space $W$ from the list of spaces and compute $M$ and $b$.
    \If{$b=0$ or the first column of $M(Q^*)$ is zero}
        \State Discard $W$ and continue with the next space.
    \EndIf
    \State Form $\mathcal{P}_0,\ldots,\mathcal{P}_T$ by selecting columns in monomial order, and choose $t\in[T]$ with $b_t-b_{t-1}\leq\eta b_t/16$.
    \State Solve \eqref{eq:product-system} over $\overline{\kappa(Q^*)}$ by Theorem~\ref{thm:find-product}.
    \If{a solution exists}
        \State Construct $W_1,W_2$ from this solution and add them to the list of spaces.
    \Else
        \State Compute $J$ by Lemma~\ref{lem:local-product}, then compute $M_0$ and $I$.
        \State Find all $i\in I$ with $M(P_i)[L_{i\ell}]=\mathbf{0}$ for every $\ell\in[m/\deg Q_i]$.
        \If{there are at least $s+1$ determined positions}
            \State Solve for $f\in\cL_{q^m}(sP_\infty)$ with $f(P_i)=y_i$ at any $s+1$ of these positions.
            \If{a solution $f$ exists and belongs to $A$}
                \State Add $(f(P_1),\ldots,f(P_n))$ to the candidate list.
            \EndIf
        \Else
            \State Compute the nonzero polynomial $\ell_i$ at every undetermined position $i\in I$.
            \State Find a nonzero $E$ satisfying \eqref{eq:local-interpolation} at these positions.
            \State Compute $W'$ by \eqref{eq:interpolation-update} and add it to the list of spaces.
        \EndIf
    \EndIf
\EndWhile
\State Remove candidates whose Hamming distance from $\mathbf{y}$ exceeds $(1-R-\varepsilon)n$.
\State Remove repeated codewords and return the remaining list.
\end{algorithmic}
\end{algorithm}

\section{Explicit Construction}\label{sec:explicit-construction}
Fix a prime $p$ and $0<\varepsilon<1$. Recall that $\eta=\varepsilon/2$, $r=\ceil{4/\eta}$ and $a=\ceil{16\log_2 r/\eta}$. We choose $D,m,q$ depending only on $p$ and $\varepsilon$, and then construct $\mathcal{X}$, $P_\infty$ and $P_1,\ldots,P_n$. We verify the genus bound in condition~\ref{cond:genus}, the degrees and distinctness of the closed points in condition~\ref{cond:degree}, and the automorphisms in condition~\ref{cond:galois}. Section~\ref{sec:polynomial-time} gives the algorithms required by condition~\ref{cond:complexity}.

\subsection{Choice of parameters}

For every integer $1\leq d<r$, set $T_d=\ceil{16(d+1)/\eta}^{2}$ and $v_d=\binom{d+T_d}{d}$. Let $u_d=2(d+1+v_d)$ and $C_d=\binom{u_d+2\cdot6^{u_d}+2}{u_d}$. When $\dim_{\F_q(\mathcal{X})}A=d$ in Section~\ref{sec:list-decoding}, we use $T=T_d$, $v=v_d$ and $C=C_d$.

Here $\eta\sqrt{T_d}/16\geq d+1$ and $\sqrt{T_d}\geq\log(T_d+1)$. Hence, $(1-\eta/16)^{-T_d}\geq\exp(\eta T_d/16)>(T_d+1)^d\geq\binom{d+T_d}{d}$, as required in Lemma~\ref{lem:choice-t}. The system \eqref{eq:product-system} has at most $u_d$ variables. Thus, the coefficient matrix in the proof of Lemma~\ref{lem:local-product} has at most $C_d$ rows.

Let $D$ be the maximum of $64$, $(a+1)^4$ and the integers $\ceil{(2d/\eta)\binom{\floor{(2/\eta)^d}+1}{d+1}}$ and $\ceil{8(d+(v_d+C_d)T_d)/\eta}$ for all $1\leq d<r$. The bounds containing the binomial coefficient are those required by Theorem~\ref{thm:list-size}. The bounds containing $(v_d+C_d)T_d$ are those required by the decoding algorithm in Section~\ref{sec:list-decoding}. In particular, $D$ depends only on $\varepsilon$.

By \cite[Corollary~3, (3.8)]{RS62}, the interval $(D,2D]$ contains more than $3D/(5\log D)$ primes. Since $D\geq64$ and $D\geq(a+1)^4$, we have $3D/(5\log D)>3\sqrt{D}/5\geq a+1$. We can therefore choose $a$ primes from this interval even after excluding $p$. Let $p_1<\cdots<p_a$ be the first $a$ primes in $(D,2D]$ other than $p$, and set $m=\prod_{j=1}^a p_j$. Then $p\nmid m$, every $p_j$ is at least $3$, and $m\leq(2D)^a$.

Let $\varphi(m)=\prod_{j=1}^a(p_j-1)$ be Euler's totient function. Set
\[
 \rho=p^{\varphi(m)\ceil{\log_p\max\{4m,64pm/(a\eta)\}}},\qquad q=\rho^2.
\]
Euler's theorem gives $m\mid(\rho-1)$, and the choice of $\rho$ gives $\rho\geq4m$ and $\rho\geq64pm/(a\eta)$. Since $p\geq2$, we have
\[
   \log_p\max\{4m,64pm/(a\eta)\}\leq1+\log_2\max\{4m,64m/(a\eta)\}.
\]
As $m\leq(2D)^a$ and $D,a$ depend only on $\varepsilon$, the exponent of $p$ in $\rho$ is bounded in terms of $\varepsilon$. Thus, $q^m=p^{O_\varepsilon(1)}$.

\subsection{The curve}

For every integer $n\geq\max\{aq,\ceil{4/\eta}\}$, set $N=p^{\ceil{\log_p(4\ceil{n/a}/q)}}$. We will construct a function field of degree $N$ over $\F_q(x_0)$ before adjoining the Kummer generator. The choice of $N$ gives $qN\geq4\ceil{n/a}$ and $N<4p\ceil{n/a}/q$.

Use the Garcia-Stichtenoth tower $\mathcal{F}_0,\mathcal{F}_1,\ldots$ from Section~\ref{subsec:gs-tower} over $\F_q=\F_{\rho^2}$. Write $N=\rho^ip^j$ with $0\leq j<\log_p\rho$. To obtain degree $N$ over $\F_q(x_0)$, we construct a field between $\mathcal{F}_i$ and $\mathcal{F}_{i+1}$ whose degree over $\mathcal{F}_i$ is $p^j$.

Let $V=\{c\in\F_q:c^\rho+c=0\}$, an $\F_p$-linear space of dimension $\log_p\rho$. For any $\F_p$-linear subspace $H$ of $\F_q$, define $P_H(Y)=\prod_{c\in H}(Y-c)$. Fix an $\F_p$-basis of $V$ and let $H$ be the span of its first $\log_p\rho-j$ elements. Write $P_H(V)=\{P_H(c):c\in V\}$. For $j>0$, it follows from \cite[Corollary~3.9(i)-(ii)]{BLR04}, with their $q$ equal to $\rho$, that $P_H$ and $P_{P_H(V)}$ are separable additive polynomials satisfying
\[
    P_{P_H(V)}(P_H(Y))=Y^\rho+Y.
\]
For $j=0$, the same identity holds since $H=V$, $P_H(Y)=Y^\rho+Y$ and $P_{P_H(V)}(Y)=Y$.

Set $w=P_H(x_{i+1})$ and $\mathcal{F}(N)=\mathcal{F}_i(w)$. For $c\in V$, the automorphism $x_{i+1}\mapsto x_{i+1}+c$ sends $w$ to $w+P_H(c)$, so it fixes $w$ exactly when $c\in H$. Hence, $[\mathcal{F}(N):\mathcal{F}_i]=|V|/|H|=p^j$ and $[\mathcal{F}(N):\F_q(x_0)]=N$. Substituting $Y=x_{i+1}$ in the identity above gives the defining equation $P_{P_H(V)}(w)=x_i^\rho/(x_i^{\rho-1}+1)$ of degree $p^j$ in $w$. If $j=0$, then $\mathcal{F}(N)=\mathcal{F}_i$.

By Lemma~\ref{lem:gs-tower}, the pole of $x_0$ is totally ramified in $\mathcal{F}_{i+1}$. It remains totally ramified in the intermediate field $\mathcal{F}(N)$, so $x_0$ has a unique pole there, which is rational and has pole order $N$. For $\alpha\in\F_q$ with $\alpha^\rho+\alpha\neq0$, the same lemma shows that the point $x_0=\alpha$ splits completely in $\mathcal{F}_{i+1}$. It therefore splits completely in $\mathcal{F}(N)$, giving $N$ distinct rational points.

The extension $\mathcal{F}_{i+1}/\mathcal{F}(N)$ has degree $\rho^{i+1}/N$. The Hurwitz formula and the genus bound in Lemma~\ref{lem:gs-tower} give $\g(\mathcal{F}(N))-1\leq(N/\rho^{i+1})(\g(\mathcal{F}_{i+1})-1)\leq\rho N$. Thus, $\g(\mathcal{F}(N))\leq\rho N+1$.

Let $\mathcal{X}$ be the smooth projective curve with function field $\F_q(\mathcal{X})=\mathcal{F}(N)(z)$, where $z^m=x_0$. Since $p\nmid m$ and $m\mid(q-1)$, this is a Kummer extension. The unique pole of $x_0$ in $\mathcal{F}(N)$ has order $N$, and $\gcd(N,m)=1$ because $N$ is a power of $p$. Therefore, the extension has degree $m$, and the pole of $x_0$ is totally ramified with a unique rational point above it~\cite[Proposition~3.7.3 and Corollary~3.7.4]{Stichtenoth09}. Denote this point by $P_\infty$. The existence of a rational point implies that the full constant field of $\F_q(\mathcal{X})$ is $\F_q$, so $\mathcal{X}$ is geometrically irreducible. We have $(x_0)_\infty=mNP_\infty$ and $(z)_\infty=NP_\infty$.

Only zeros and poles of $x_0$ in $\mathcal{F}(N)$ can ramify in the Kummer extension. The sum of the degrees of the distinct zeros and poles is at most $2N$, since the zero and pole divisors of $x_0$ both have degree $N$. The extension is tamely ramified, so each ramified point of $\mathcal{F}(N)$ contributes at most $m-1$ times its degree to the degree of the different. The Hurwitz formula therefore gives $2\g-2\leq m(2\g(\mathcal{F}(N))-2)+2(m-1)N$. Using $\g(\mathcal{F}(N))\leq\rho N+1$, we obtain $\g\leq m(\rho+1)N+1$.

Since $n\geq a$, we have $N<4p\ceil{n/a}/q\leq8pn/(aq)$. Together with $q=\rho^2$ and $\rho+1\leq2\rho$, the genus bound gives $\g/n\leq16pm/(a\rho)+1/n$. The inequalities $\rho\geq64pm/(a\eta)$ and $n\geq4/\eta$ bound both terms by $\eta/4$. Hence, $\g\leq\eta n/2$, as required by condition~\ref{cond:genus}. We will choose $0\leq s<n$ when defining the message space.

\subsection{The evaluation points and automorphisms}

\begin{lemma}\label{lem:constructed-closed-points}
For every $j\in[a]$, the curve $\mathcal{X}$ has at least $qN/2$ closed points $Q$ of degree $p_j$ with $x_0(Q)\in\F_q$ and $x_0(Q)^\rho+x_0(Q)\neq0$.
\end{lemma}

\begin{proof}
Fix $j\in[a]$. Since $\F_q^*$ is cyclic and $m\mid(q-1)$, the map $\alpha\mapsto\alpha^{(q-1)/m}$ takes each $m$-th root of unity as a value exactly $(q-1)/m$ times. Exactly $p_j-1$ of these roots have multiplicative order $p_j$. Excluding the at most $\rho$ solutions of $\alpha^\rho+\alpha=0$ leaves at least $(q-1)(p_j-1)/m-\rho$ elements $\alpha\in\F_q^*$ for which $\alpha^\rho+\alpha\neq0$ and $\alpha^{(q-1)/m}$ has order $p_j$.

For each such $\alpha$, the point $x_0=\alpha$ splits into $N$ rational points in $\mathcal{F}(N)$. At each of these points, the Kummer equation reduces to $Y^m-\alpha=0$, which has $m$ distinct roots since $p\nmid m$ and $\alpha\neq0$. Each root $\zeta$ satisfies $\zeta^q=\zeta\alpha^{(q-1)/m}$. Since $\alpha^{(q-1)/m}\in\F_q^*$ has order $p_j$, every Frobenius orbit has size $p_j$. Thus, $Y^m-\alpha$ has $m/p_j$ irreducible factors over $\F_q$, each of degree $p_j$. By \cite[Theorem~3.3.7]{Stichtenoth09}, these factors give $m/p_j$ distinct closed points of degree $p_j$ above each of the $N$ rational points.

Closed points above distinct points of $\mathcal{F}(N)$ are distinct. The total number of degree-$p_j$ points is therefore at least
\[
    N\left(\frac{(q-1)(p_j-1)}{m}-\rho\right)\frac{m}{p_j}
    \geq N\left(\frac{2(q-1)}{3}-\frac{q}{12}\right)
    \geq\frac{qN}{2}.
\]
The first inequality uses $1-1/p_j\geq2/3$ and $\rho m/p_j\leq q/12$, which follow from $p_j\geq3$ and $\rho\geq4m$. The last uses $q\geq16$.
\end{proof}

Partition $[n]$ into $I_j=\{i\in[n]:i\equiv j\pmod a\}$ for $j\in[a]$. Each $I_j$ has at most $\ceil{n/a}$ elements. Lemma~\ref{lem:constructed-closed-points} supplies at least $qN/2\geq2\ceil{n/a}$ closed points of degree $p_j$. Choose $|I_j|$ distinct such points and denote them by $Q_i$, $i\in I_j$. Points assigned to different sets have different degrees because $p_1,\ldots,p_a$ are distinct. Thus, $Q_1,\ldots,Q_n$ are pairwise distinct.

Since $p_j\mid m$, each $Q_i$ with $i\in I_j$ has a point $P_i\in\mathcal{X}(\F_{q^{p_j}})\subseteq\mathcal{X}(\F_{q^m})$ above it. Choose one such $P_i$ for each $i$. All the $P_i$ are distinct, and $P_i\neq P_\infty$ because $x_0(P_i)\in\F_q$. We have $D<\deg Q_i=p_j\leq2D$ for $i\in I_j$, which verifies condition~\ref{cond:degree}.

For each $j\in[a]$, define $\sigma_j(c)=c^{q^{m/p_j}}$ on $\F_{q^m}$. If $i\in I_\ell$ with $\ell\neq j$, then $p_\ell\mid m/p_j$, so $\sigma_j$ fixes $\F_{q^{p_\ell}}$ and therefore fixes $P_i$. Thus, $|\{i\in[n]:\sigma_j(P_i)\neq P_i\}|\leq|I_j|\leq\ceil{n/a}$. Also, $\gcd(m/p_1,\ldots,m/p_a)=1$, so the powers $\sigma_1,\ldots,\sigma_a$ of Frobenius generate $\Gal(\F_{q^m}/\F_q)$. This verifies condition~\ref{cond:galois}.

\subsection{The message space}

Fix an integer $1\leq k<(1-\varepsilon)n$. By the Riemann-Roch theorem, $\dim_{\F_q}\cL_q((k+\g-1)P_\infty)\geq k$. We can therefore choose $s$ as the smallest nonnegative integer with $\dim_{\F_q}\cL_q(sP_\infty)\geq k$, and $s\leq k+\g-1$. Since $P_\infty$ is rational, $\dim_{\F_q}\cL_q(0)=1$ and the dimension increases by at most one whenever the pole order bound increases by one. The minimal choice of $s$ therefore gives $\dim_{\F_q}\cL_q(sP_\infty)=k$.

The bounds $k<(1-\varepsilon)n$ and $\g\leq\eta n/2=\varepsilon n/4$ give $0\leq s\leq k+\g-1<n$. Hence, both $\g\leq\eta n/2$ and $0\leq s<n$ in condition~\ref{cond:genus} hold.

Extending the constant field gives $\dim_{\F_{q^m}}\cL_{q^m}(sP_\infty)=k$. Since $s<n$, the one-point AG code $\cC$ defined in Section~\ref{subsec:one-point-codes} has length $n$, dimension $k$ and rate $R=k/n$.

\begin{thm}\label{thm:explicit-construction}
Fix a prime $p$ and $0<\varepsilon<1$, and let $q,m$ be the parameters chosen in this section. For every integer $n\geq\max\{aq,\ceil{4/\eta}\}$ and every integer $1\leq k<(1-\varepsilon)n$, the construction in this section gives a one-point AG code over $\F_{q^m}$ of length $n$ and dimension $k$ satisfying conditions~\ref{cond:genus}-\ref{cond:galois}. Its alphabet size is $q^m=p^{O_\varepsilon(1)}$.
\end{thm}

\begin{proof}
The Kummer curve satisfies $\g\leq\eta n/2$, and the choice of $s$ gives $s<n$ and dimension $k$. The chosen closed points and Frobenius automorphisms satisfy conditions~\ref{cond:degree} and~\ref{cond:galois}. Finally, the choices of $m$ and $\rho$ give $q^m=p^{O_\varepsilon(1)}$.
\end{proof}

In Section~\ref{sec:polynomial-time}, we compute a generator matrix of $\cC$ and prove that construction and list decoding take deterministic time polynomial in $n$.

\section{Polynomial-Time Implementation}\label{sec:polynomial-time}
We show that the codes in Section~\ref{sec:explicit-construction} can be constructed and decoded deterministically in time polynomial in $n$. Throughout this section, $p$ and $\varepsilon$ are fixed. Thus, $q,m,D,d,T,v,C$ are bounded independently of $n$, and $N,\g,s=O(n)$.

We use the algorithms in \cite{Shoup90,Shoup91} to construct irreducible polynomials and factor univariate polynomials over finite fields. For fixed characteristic, both algorithms take deterministic time polynomial in the degree of the polynomial and the logarithm of the field size.

\subsection{Computing the code}\label{subsec:computing-code}

The parameters $D,m,q$ and the primes $p_1,\ldots,p_a$ depend only on $p$ and $\varepsilon$. For each $j\in[a]$, we enumerate the elements $\alpha\in\F_q$ such that $\alpha^\rho+\alpha\neq0$ and $\alpha^{(q-1)/m}$ has order $p_j$. Starting with $x_0=\alpha$, we solve the tower equations successively over $\F_q$. For the intermediate field $\mathcal{F}(N)$, we compute $w=P_H(x_{i+1})$ and retain the distinct tuples $(x_0,\ldots,x_i,w)$. For each tuple, we find the roots of $z^m=\alpha$ in $\F_{q^m}$ and choose one root from each orbit under the $q$-th power Frobenius map. Each chosen root, together with the tuple, gives a point over $\F_{q^m}$ whose Frobenius orbit has size $p_j$. Lemma~\ref{lem:constructed-closed-points} guarantees at least $qN/2\geq2\ceil{n/a}$ distinct orbits. We choose $|I_j|$ of these orbits and one point $P_i$ from each, indexed by $i\in I_j$. Thus, the underlying closed points $Q_i$ are pairwise distinct, as required by condition~\ref{cond:degree}. Since the tower has $O(\log n)$ levels, each containing $O(N)=O(n)$ points, and both $\F_q$ and $\F_{q^m}$ are fixed, these computations take deterministic polynomial time.

We use the following special case of the algorithm of Hess~\cite{Hess02}, with the running time analysis of Eisentr\"ager and Hallgren~\cite[Algorithm~B.8 and Theorem~B.9]{EH13}.

\begin{lemma}\label{lem:compute-rr}
Let $\F_q(\mathcal{X})=\F_q(x_0,\theta)$ be a separable extension of $\F_q(x_0)$ given by a monic irreducible polynomial $F(X,Y)\in\F_q[X,Y]$ with $F(x_0,\theta)=0$. Suppose that $x_0$ has a unique pole $P_\infty$, which is rational over $\F_q$. For fixed characteristic and any nonnegative integer $h$, a basis of $\cL_q(hP_\infty)$ over $\F_q$ can be computed deterministically in time polynomial in $\deg_X F$, $\deg_Y F$, $\log q$ and $h$.
\end{lemma}

Since $P_\infty$ is the unique pole of $x_0$, the functions with no poles outside $P_\infty$ form the integral closure of $\F_q[x_0]$ in $\F_q(\mathcal{X})$. We compute a basis of this ring over $\F_q[x_0]$ and the corresponding basis at infinity as in \cite[p.~340 and Lemma~B.2]{EH13}, using the algorithm of \cite[Theorem~1]{Chistov89}. In Algorithm~B.8 of \cite{EH13}, the unit ideal represents the finite part of $hP_\infty$, and the integer $h$ specifies its coefficient at the only place above infinity. For fixed characteristic, the required factorizations over finite fields take deterministic polynomial time by \cite{Shoup91}.

\begin{prop}\label{prop:construction-computation}
For the curve and evaluation points constructed in Section~\ref{sec:explicit-construction}, a basis of $\cL_q(hP_\infty)$ can be computed deterministically in time polynomial in $n$ for every nonnegative integer $h$ bounded by a polynomial in $n$. The function field operations, computations of coordinates in these bases and evaluations at $P_1,\ldots,P_n$ used in our algorithms also take deterministic polynomial time.
\end{prop}

\begin{proof}
\emph{Function field operations.}
We have $[\F_q(\mathcal{X}):\F_q(x_0)]=mN=O(n)$. The tower equations in Section~\ref{subsec:gs-tower}, together with the intermediate and Kummer extensions in Section~\ref{sec:explicit-construction}, give $O(\log n)$ separable extensions, each of constant degree. For each extension, we take the powers of its generator as a basis over the preceding field. Taking products of these powers gives a basis $\omega_1,\ldots,\omega_{mN}$ of $\F_q(\mathcal{X})$ over $\F_q(x_0)$. We write each function $f\in\F_q(\mathcal{X})$ as $f=\sum_{j=1}^{mN}c_j(x_0)\omega_j$, where each $c_j(x_0)$ is represented as a quotient of two coprime polynomials.

We first bound the degrees of these polynomials. By the tower equations, $x_{i-1}$ satisfies a polynomial of degree $\rho$ over $\F_q(x_i)$. Hence, $[\mathcal{F}_i:\F_q(x_i)]\leq\rho^i$. It follows that the pole divisor of each tower generator on $\mathcal{X}$ has degree $O(n)$. The same holds for $w$, since it is a polynomial of constant degree in $x_{i+1}$, and for $z$, since $(z)_\infty=NP_\infty$. Each $\omega_j$ is a product of powers of $O(\log n)$ such functions, with bounded exponents. Thus, its pole divisor has degree $O(n\log n)$.

Let $\operatorname{Tr}$ denote the trace from $\F_q(\mathcal{X})$ to $\F_q(x_0)$. Multiplying the expansion of $f$ by $\omega_i$ and taking traces gives $\sum_{j=1}^{mN}\operatorname{Tr}(\omega_i\omega_j)c_j(x_0)=\operatorname{Tr}(f\omega_i)$ for each $i\in[mN]$. Since the extension is separable, the coefficient matrix $(\operatorname{Tr}(\omega_i\omega_j))_{i,j\in[mN]}$ is nonsingular. The degree of the pole divisor of the trace of a function is at most that of the function itself. Indeed, write the pole divisor of a function as $\sum_P a_P P$. For each point $Q$ of $\F_q(x_0)$, multiplying the function by a local parameter at $Q$ raised to the power $\sum_{P\mid Q}a_P$ makes it integral at every point above $Q$. Since the trace of an integral element is integral, the trace has pole order at most $\sum_{P\mid Q}a_P$ at $Q$. Summing over all $Q$ and using $\deg Q\leq\deg P$ for $P\mid Q$ gives the desired bound. Also, for a rational function in $\F_q(x_0)$ written as a quotient of two coprime polynomials, the degree of its pole divisor equals the larger of the two polynomial degrees. Thus, if the pole divisor of $f$ has degree polynomial in $n$, the numerators and denominators of $\operatorname{Tr}(\omega_i\omega_j)$ and $\operatorname{Tr}(f\omega_i)$ have polynomial degree. Clearing denominators and applying Cramer's rule shows that the numerators and denominators of $c_1(x_0),\ldots,c_{mN}(x_0)$ also have polynomial degree.

We compute the multiplication table of each successive field using that of the preceding field. The coefficients of each defining polynomial can be computed using a constant number of operations in the preceding field. Since each extension has constant degree, the product of two basis elements can be computed by reducing powers of the new generator using its defining equation and performing a constant number of operations in the preceding field. The above bounds on the pole divisors of the basis functions and their products also hold in each intermediate field. Thus, the same argument shows that the entries of each multiplication table are rational functions whose numerators and denominators have polynomial degree. Since each basis has at most $mN=O(n)$ elements, each table can be computed in polynomial time from the preceding one. There are $O(\log n)$ extensions, so computing all these tables takes polynomial time. We can then multiply functions using these tables and find inverses by solving linear equations. To solve a linear system over $\F_q(\mathcal{X})$, we expand its entries and unknowns in the basis $\omega_1,\ldots,\omega_{mN}$ and compare coefficients. This gives a linear system over $\F_q(x_0)$. After clearing denominators, the computations use polynomial arithmetic and Gaussian elimination on matrices of polynomial size with entries of polynomial degree.

\smallskip\noindent\emph{Riemann-Roch bases.}
To apply Lemma~\ref{lem:compute-rr}, we first compute a single generator $\theta$ of $\F_q(\mathcal{X})$ over $\F_q(x_0)$ and its minimal polynomial.

Starting with $\theta=0$, whenever a generator $\beta$ is adjoined to $\F_q(x_0,\theta)$, we test $\gamma=\theta+x_0^j\beta$ for $0\leq j\leq\binom{mN}{2}$. Two distinct embeddings of $\F_q(x_0,\theta,\beta)$ over $\F_q(x_0)$ can agree on $\theta+c\beta$ for at most one $c\in\F_q(x_0)$, since $\theta$ and $\beta$ generate the field. There are at most $mN$ embeddings, so at most $\binom{mN}{2}$ choices of $j$ fail to give a generator. For each choice, we compute the rank of $1,\gamma,\ldots,\gamma^{mN-1}$ over $\F_q(x_0)$. When this rank equals $[\F_q(x_0,\theta,\beta):\F_q(x_0)]$, we replace $\theta$ by $\gamma$ and proceed to the next extension.

Since $j=O(n^2)$ and the pole divisors of $x_0$ and $\beta$ have degree $O(n)$, each replacement increases the degree of the pole divisor of $\theta$ by at most $O(n^3)$. After $O(\log n)$ extensions, we obtain $\F_q(\mathcal{X})=\F_q(x_0,\theta)$. The pole divisors of $\theta,\ldots,\theta^{mN}$ have polynomial degree, so linear algebra gives the minimal polynomial of $\theta$ in polynomial time. Multiplying $\theta$ by a common denominator of the coefficients of its minimal polynomial gives a generator satisfying a monic irreducible polynomial $F(X,Y)\in\F_q[X,Y]$, with both $\deg_X F$ and $\deg_Y F$ polynomial in $n$.

Since $P_\infty$ is the unique pole of $x_0$ and is rational over $\F_q$, Lemma~\ref{lem:compute-rr} gives a basis of $\cL_q(hP_\infty)$ in deterministic polynomial time whenever $h$ is bounded by a polynomial in $n$. We express the resulting basis functions in terms of $\omega_1,\ldots,\omega_{mN}$ using the multiplication tables and linear systems just described.

\smallskip\noindent\emph{Coordinates and evaluations.}
To find the coordinates of a function in a Riemann-Roch basis, we write it as an unknown $\F_q$-linear combination of the basis functions. Comparing the coefficients of $\omega_1,\ldots,\omega_{mN}$, clearing denominators and comparing powers of $x_0$ gives a linear system of polynomial size over $\F_q$.

To evaluate a function $f$ with no pole at $P_i$, write $f=\sum_{j=1}^{mN}c_j(x_0)\omega_j$ with a common denominator $B(x_0)\in\F_q[x_0]$. Let $\alpha=x_0(P_i)$. If $B(\alpha)\neq0$, we substitute the known coordinates of $P_i$ into this expression for $f$.

If $B(\alpha)=0$, let $c$ be the multiplicity of $\alpha$ as a root of $B$. Since $P_i$ is unramified over $x_0=\alpha$, the function $x_0-\alpha$ has a zero of order one at $P_i$ and is therefore a local parameter there. Using the defining equations, we compute the expansion of each generator in powers of $x_0-\alpha$ up to degree $c$. The coefficients are obtained successively by solving linear equations, since the derivative of each defining equation with respect to its new generator is nonzero at $P_i$. Since $f$ has no pole at $P_i$, its value is the coefficient of $(x_0-\alpha)^c$ in $Bf$ divided by the coefficient of $(x_0-\alpha)^c$ in $B$. As $c\leq\deg B$, only polynomially many coefficients are needed.

For functions in $\F_{q^m}(\mathcal{X})$, we use the constant basis $e_1,\ldots,e_m$ in \eqref{eq:constant-basis}. We multiply functions using the products $e_i e_j$ and find inverses by linear algebra over $\F_q(\mathcal{X})$. For $f\in\cL_{q^m}(hP_\infty)$, each of its $m$ coefficients belongs to $\cL_q(hP_\infty)$, so we can evaluate them separately at every $P_i$. Since $m$ is fixed, these computations also take polynomial time.
\end{proof}

The construction satisfies $\g\leq\eta n/2$, so $n>2\g-2$. The Riemann-Roch theorem then gives $\g=n+1-\dim_{\F_q}\cL_q(nP_\infty)$. By Proposition~\ref{prop:construction-computation}, we can compute $\g$ in polynomial time. We then find the smallest $s$ satisfying $\dim_{\F_q}\cL_q(sP_\infty)\geq k$ by binary search on $0\leq s\leq k+\g-1$.

Let $\phi_1,\ldots,\phi_k$ be a basis of $\cL_q(sP_\infty)$ over $\F_q$. Since these functions also form a basis of $\cL_{q^m}(sP_\infty)$ over $\F_{q^m}$, the matrix $(\phi_j(P_i))_{j\in[k],i\in[n]}$ is a generator matrix of $\cC$ over $\F_{q^m}$. By Proposition~\ref{prop:construction-computation}, this matrix can be computed deterministically in time polynomial in $n$.

\subsection{Constructing the auxiliary closed point}

Recall that $h=\g+\floor{D\eta n/2}=O(n)$ in the decoding algorithm.

\begin{lemma}\label{lem:auxiliary-point}
For the curve constructed in Section~\ref{sec:explicit-construction}, we can construct a closed point $Q^*$ with $\deg Q^*>\max\{vTs,2D,CTs,h\}$ and $\deg Q^*=O(n^3)$. Moreover, we can compute its residue field and evaluate bases of $\cL_q(TsP_\infty)$ and $\cL_q(hP_\infty)$ at $Q^*$, all deterministically in time polynomial in $n$.
\end{lemma}

\begin{proof}
Choose $e\in\{2\g+1,2\g+2\}$ such that $p\nmid e$. By \cite[Corollary~2.11]{GRSZ26}, there are functions $x,y\in\F_q(\mathcal{X})$ with $(x)_\infty=eP_\infty$ and $(y)_\infty=(e+1)P_\infty$. To find $x$, we use Proposition~\ref{prop:construction-computation} to choose a basis function of $\cL_q(eP_\infty)$ outside $\cL_q((e-1)P_\infty)$. We find $y$ in the same way, with $e+1$ in place of $e$.

We have $[\F_q(\mathcal{X}):\F_q(x)]=e$ and $[\F_q(\mathcal{X}):\F_q(y)]=e+1$. Since $[\F_q(\mathcal{X}):\F_q(x,y)]$ divides both $e$ and $e+1$, we obtain $\F_q(\mathcal{X})=\F_q(x,y)$. Moreover, the extension over $\F_q(x)$ is separable since $p\nmid e$.

Let $F(X,Y)\in\F_q[X,Y]$ be the irreducible polynomial satisfying $F(x,y)=0$, monic in $Y$. Such a polynomial exists since $y$ has no poles outside the unique pole of $x$ and is therefore integral over $\F_q[x]$. The two extension degrees give $\deg_Y F=e$ and $\deg_X F=e+1$. To compute $F$, we express $-y^e$ as an $\F_q$-linear combination of the functions $x^iy^j$ with $0\leq i\leq e+1$ and $0\leq j<e$. Comparing coordinates in a basis of $\cL_q(2e(e+1)P_\infty)$ gives a linear system with a unique solution, since $F(x,Y)$ is the monic minimal polynomial of $y$ over $\F_q(x)$.

Since $F$ is separable in $Y$, its discriminant with respect to $Y$ is a nonzero polynomial in $X$ of degree at most $(2e-1)(e+1)$. Set $\mu=1+\max\{vTs,2D,CTs,h,(2e-1)(e+1)\}$. By \cite{Shoup90}, we can construct a monic irreducible polynomial $\pi(X)\in\F_q[X]$ of degree $\mu$ in deterministic polynomial time.

Reduce the coefficients of $F$ modulo $\pi$. Factor the resulting polynomial over $\F_q[X]/(\pi)$ using \cite{Shoup91}. Since $\deg\pi$ is greater than the degree of the discriminant of $F$, the polynomial has no repeated factors. By \cite[Theorem~3.3.7]{Stichtenoth09}, each irreducible factor gives a closed point of $\mathcal{X}$ above the closed point of $\F_q(x)$ defined by $\pi$. Choose one factor $\psi(Y)$ and let $Q^*$ be the closed point it defines.

We have $\kappa(Q^*)=(\F_q[X]/(\pi))[Y]/(\psi)$, where the images of $X$ and $Y$ are $x(Q^*)$ and $y(Q^*)$, respectively. Thus, $\mu\leq\deg Q^*=\mu\deg\psi\leq e\mu$. Since $e=O(n)$ and $\mu=O(n^2)$, we have $\deg Q^*=O(n^3)$. By the choice of $\mu$, we also have $\deg Q^*>\max\{vTs,2D,CTs,h\}$. The construction of $Q^*$ and its residue field takes deterministic polynomial time.

It remains to evaluate the basis functions at $Q^*$. For $f\in\cL_q(TsP_\infty)$ or $f\in\cL_q(hP_\infty)$, consider the $(e+1)\mu$ functions
\[
    x^i f \quad (0\leq i<\mu), \qquad x^i y^j \quad (0\leq i<\mu,\ 0\leq j<e).
\]
Since $\mu-1\geq\max\{Ts,h,(e-1)(e+1)\}$, all these functions belong to $\cL_q((e+1)(\mu-1)P_\infty)$. This space has dimension at most $(e+1)(\mu-1)+1<(e+1)\mu$. Thus, comparing coordinates in a basis gives a nonzero linear relation of the form
\[
    a_e(x)f=\sum_{j=0}^{e-1}a_j(x)y^j,\qquad a_j\in\F_q[X],\quad\deg a_j<\mu \quad (0\leq j\leq e).
\]
Since $1,y,\ldots,y^{e-1}$ are linearly independent over $\F_q(x)$, we have $a_e\neq0$. Also, $\deg a_e<\deg\pi$, so $a_e(x(Q^*))\neq0$. We compute $f(Q^*)$ by evaluating the right side at $Q^*$ and dividing by $a_e(x(Q^*))$. All the Riemann-Roch spaces used above have pole order bounds of $O(n^3)$. Thus, by Proposition~\ref{prop:construction-computation}, we can evaluate both bases in deterministic polynomial time. We compute these values only once and use $\F_q$-linear combinations for all subsequent evaluations at $Q^*$.
\end{proof}

The construction of $Q^*$ uses Riemann-Roch bases, coordinates in these bases, function field operations and the finite field algorithms in \cite{Shoup90,Shoup91}. It also works for other curves when these computations take deterministic polynomial time. For the curve in Section~\ref{sec:explicit-construction}, Proposition~\ref{prop:construction-computation} provides the bases, coordinates, function field operations and evaluations at $P_1,\ldots,P_n$. Lemma~\ref{lem:auxiliary-point} provides $Q^*$, its residue field and evaluations at $Q^*$. This verifies condition~\ref{cond:complexity} and completes the verification of all four conditions in Section~\ref{sec:list-size-bound}.

\subsection{Finding \texorpdfstring{$\ell$ and $G$}{ell and G}}

\begin{thm}\label{thm:find-product}
Given $M(Q^*)$, $\mathcal{P}_1$ and $\mathcal{P}_{t-1}$, we can decide deterministically in time polynomial in $n$ whether \eqref{eq:product-system} has a solution over $\overline{\kappa(Q^*)}$. If a solution exists, we can compute one over a finite extension $F'/\kappa(Q^*)$ with $[F':\kappa(Q^*)]=O_\varepsilon(1)$ in the same time. In particular, we obtain nonzero polynomials $\ell,G$ with $M(Q^*)[\ell G]=\mathbf{0}$.
\end{thm}

\begin{proof}
We adapt the proof of \cite[Lemma~6.17, Appendix~A]{AGG26} to the finite field $\kappa(Q^*)$. The system \eqref{eq:product-system} has $u=2(b_1+b_{t-1})$ variables, and each equation has total degree at most two. By Lemma~\ref{lem:polynomial-zero}, we can decide whether the system has a solution over $\overline{\kappa(Q^*)}$ by solving a linear system with at most $C$ rows, as in the proof of Lemma~\ref{lem:local-product}.

If a solution exists, we choose the values of the variables one at a time, keeping the remaining equations solvable over the algebraic closure. At each step, we treat the next variable as a parameter and compare coefficients in the remaining variables as in Lemma~\ref{lem:polynomial-zero}. The resulting matrix has at most $C$ rows, and its entries have degree at most two in the parameter. Thus, the minors used to choose the next value have degree at most $2C$. When no variables remain, we check the constant equations directly.

Only two steps of the proof change when we work over a finite field. When we need a root of a nonzero minor, we factor it over the current finite field using \cite{Shoup91}. We test one root of each irreducible factor in the extension defined by that factor and choose one for which the remaining equations still have a common zero over the algebraic closure. If no variables remain, we simply check that all the equations hold. When we need a value at which a nonzero minor does not vanish, we test any $2C+1$ distinct elements of $\kappa(Q^*)$. Since $\deg Q^*>2D$ and $D\geq C$, the field contains enough elements, which we can list using a basis over $\F_q$.

Each step increases the extension degree by a factor of at most $2C$. Thus, after all $u$ steps, we have $[F':\kappa(Q^*)]\leq(2C)^u=O_\varepsilon(1)$. Products of the successive power bases give a basis of $F'$ over $\kappa(Q^*)$. Since $\deg Q^*=O(n^3)$ by Lemma~\ref{lem:auxiliary-point}, each element of $F'$ can be represented by $O_\varepsilon(n^3)$ elements of $\F_q$. The matrix sizes and polynomial degrees depend only on $\varepsilon$, so all the computations take deterministic polynomial time for fixed $p$ and $\varepsilon$. The last two equations in \eqref{eq:product-system} ensure that $\ell$ and $G$ are nonzero.
\end{proof}

\subsection{Running time of construction and decoding}

\begin{thm}\label{thm:running-time}
For fixed $p$ and $\varepsilon$, a generator matrix of each code in Theorem~\ref{thm:explicit-construction} can be computed deterministically in time polynomial in $n$. For every $\mathbf{y}\in\F_{q^m}^n$, Algorithm~\ref{alg:list-decoding} finds all codewords at Hamming distance at most $(1-k/n-\varepsilon)n$ from $\mathbf{y}$ in deterministic polynomial time. The list contains at most $\floor{2(1-k/n)/\varepsilon}$ codewords.
\end{thm}

\begin{proof}
Section~\ref{subsec:computing-code} shows how to compute the generator matrix in deterministic polynomial time. Theorem~\ref{thm:explicit-construction} gives conditions~\ref{cond:genus}-\ref{cond:galois}, and Proposition~\ref{prop:construction-computation} and Lemma~\ref{lem:auxiliary-point} give condition~\ref{cond:complexity}. The choice of $D$ in Section~\ref{sec:explicit-construction} satisfies the lower bounds in Theorems~\ref{thm:list-size} and~\ref{thm:list-decoding}. By Theorem~\ref{thm:find-product}, we can solve \eqref{eq:product-system} in deterministic polynomial time. Thus, Theorem~\ref{thm:list-decoding} gives the correctness and running time of Algorithm~\ref{alg:list-decoding}, and Theorem~\ref{thm:list-size} gives the stated list size bound.
\end{proof}

\section*{Acknowledgements}
We would like to thank Zihan Zhang for helpful discussions on the problem of constructing explicit list-decodable AG codes.

\bibliographystyle{alpha}
\bibliography{refs}

\end{document}